\documentclass[journal]{IEEEtran}
\IEEEoverridecommandlockouts
\usepackage{cite}
\usepackage{amsmath,amssymb,amsfonts}
\usepackage[amsmath,thmmarks]{ntheorem}
\usepackage{algorithmic}
\usepackage{graphicx}
\usepackage{epsfig} 
\usepackage{epstopdf} 
\usepackage{textcomp}
\usepackage{xcolor}
\usepackage{multirow}
\usepackage{subcaption} 
\usepackage[table]{xcolor}
\newenvironment{proof}{{\indent \indent \it Proof:}}{\hfill $\blacksquare$\par}

{\theoremheaderfont{\itshape}
\theorembodyfont{\upshape}
\theoremseparator{:}
\newtheorem{proposition}{\hspace{1em}Proposition}}

{\theoremheaderfont{\itshape}
\theorembodyfont{\upshape}
\theoremseparator{:}
\newtheorem{corollary}{\hspace{1em}Corollary}}

{\theoremheaderfont{\itshape}
\theorembodyfont{\upshape}
\theoremseparator{:}
}

{\theoremheaderfont{\itshape}
\theorembodyfont{\upshape}
\theoremseparator{:}
}

{\theoremheaderfont{\itshape}
\theorembodyfont{\upshape}
\theoremseparator{:}
\newtheorem{remark}{\hspace{1em}Remark}}

{\theoremheaderfont{\itshape}
\theorembodyfont{\upshape}
\theoremseparator{:}
}
\usepackage{indentfirst}
\usepackage{array}
\usepackage{bm}
\usepackage[caption=false,font=footnotesize,labelfont=rm,textfont=rm]{subfig}
\usepackage{stfloats}
\usepackage{url}
\usepackage{verbatim}
\usepackage{caption}
\usepackage{float}
\usepackage{balance}
\usepackage{diagbox}
\usepackage{booktabs}

\allowdisplaybreaks[4]

\makeatletter

\newcommand{\Rmnum}[1]{\expandafter\@slowromancap\romannumeral #1@}
\makeatother

\def\BibTeX{{\mathrm B\kern-.05em{\sc i\kern-.025em b}\kern-.08em
    T\kern-.1667em\lower.7ex\hbox{E}\kern-.125emX}}

\usepackage {setspace}

\makeatletter
\newcommand\notsotiny{\@setfontsize\notsotiny\@vipt\@viipt}
\makeatother

\usepackage[explicit]{titlesec}
 
\titlespacing*{\section}{0pt}{1.2ex plus .0ex minus .0ex}{.3ex plus .0ex}
\titlespacing*{\subsection}{0pt}{1.2ex plus .0ex minus .0ex}{.3ex plus .0ex}
\begin{document}
\title{Pinching Antenna System-Aided UAV Communications With Joint Vertical-Horizontal Waveguides
}

\author{Fucheng Zhao, Kunrui Cao, Jiwei Tian, Chao Shen,~\IEEEmembership{Fellow,~IEEE}, Ximing Wang, \\Lu Lv,~\IEEEmembership{Member,~IEEE}, and Panagiotis D. Diamantoulakis,~\IEEEmembership{Senior Member,~IEEE}, \\and George K. Karagiannidis,~\IEEEmembership{Fellow,~IEEE}

\thanks{
    Fucheng Zhao, Kunrui Cao and Ximing Wang are with the Information Support Force Engineering University, Wuhan 430035, China, and also with the School of Information and Communications, National University of Defense Technology, Wuhan 430035, China (e-mail: zhaofucheng@nudt.edu.cn; krcao@nudt.edu.cn; wangximing@isfeu.edu.cn).

   Jiwei Tian and Chao Shen are with the School of Cyber Science and Engineering, Xi’an Jiaotong University, Xi’an 710049, China (e-mail: tianjiwei2016@163.com; chaoshen@mail.xjtu.edu.cn).
    
   Lu Lv is with the State Key Laboratory of Integrated Services Networks, Xidian University, Xi’an 710071, China (e-mail: lulv@xidian.edu.cn).

   Panagiotis D. Diamantoulakis and George K. Karagiannidis are with the Aristotle University of Thessaloniki, 54124 Thessaloniki, Greece (e-mail: padiaman@auth.gr; geokarag@auth.gr).
  }
}
\maketitle

\begin{abstract}
Pinching antenna systems (PASs) enable flexible adjustment of pinching antenna (PA) positions along dielectric waveguides to reduce free-space propagation distances. Most existing PAS studies have focused on horizontal waveguide deployments. This paper investigates PAS-aided unmanned aerial vehicle (UAV) communications with joint vertical-horizontal dielectric waveguides. Two UAV deployment scenarios, namely the front-side and rooftop scenarios, are considered to represent ultra-low-altitude and low-altitude UAV communications, respectively. In both scenarios, an energy-constrained UAV first harvests energy from a power station (PS) and then transmits information to an access point (AP). We analyze the PA positions that minimize the free-space propagation distances and derive closed-form expressions for outage probability under a three-dimensional (3D) random UAV location model. We further derive a closed-form expression for the optimal separation between the two waveguides by minimizing the maximum product of the squared PA-to-UAV distances over the UAV service region. The PS transmit-power threshold for zero outage is derived, and the near-threshold outage probability is shown to follow two scaling laws with exponents of $2$ and $3/2$. Numerical results validate the theoretical analysis and show how the UAV deployment geometry affects outage performance. The proposed PAS improves uplink communication reliability through location-adaptive PA placement, achieving lower outage probability than the discrete PAS, fixed PAS, and direct PS/AP benchmarks under the considered settings.
\end{abstract}


\section{Introduction}
\subsection{Background and Related Works}
With the commercial deployment of fifth-generation (5G) systems, sixth-generation (6G) wireless systems have attracted increasing research attention. Compared with 5G, 6G is expected to support a wider range of capabilities, among which global coverage is a fundamental requirement \cite{10054381}. To provide seamless connectivity in diverse scenarios, unmanned aerial vehicles (UAVs) have been regarded as an effective complement to terrestrial wireless systems. Owing to their flexible deployment and high mobility, UAVs can operate as aerial base stations to enhance network coverage or as mobile terminals in cellular systems \cite{9520341,8660516}. They also play an important role in the low-altitude economy and 6G-enabled Internet of Things services \cite{10812728,9184022}. By establishing line-of-sight (LoS) links, adjusting their positions, and approaching edge devices when needed, UAVs can support various applications, such as urban air mobility, environmental monitoring, and disaster response \cite{11397335}. These applications place more stringent demands on wireless systems in terms of coverage, adaptability, and reliability. However, conventional wireless architectures may face difficulties in meeting these requirements due to severe path loss and limited deployment flexibility. 

Flexible-antenna systems can shape wireless channels through reconfigurable antenna deployment or propagation control \cite{11247926}. The reconfigurable intelligent surface (RIS) is one representative architecture. By adjusting the phase shifts of passive reflecting elements, RIS can modify the propagation environment and improve signal transmission, especially in millimeter-wave (mmWave) and terahertz (THz) communications \cite{9847080,10649605}. RIS has also been integrated with UAV communications to improve coverage flexibility and link reliability \cite{9656117}. 
In addition to RIS, the fluid-antenna system (FAS) has been studied to exploit antenna-position flexibility. In FAS, an antenna can switch among multiple ports within a limited space and select a position with more favorable channel conditions, which can improve outage performance \cite{9264694}. FAS has also been extended to multiple access, where users select suitable antenna positions to reduce interference and improve the signal-to-interference ratio \cite{9650760}. More recently, FAS has been studied for uplink capacity maximization, where the transmit power and the antenna positions at both the user side and the base station side are jointly optimized \cite{11049889}. FAS has also been applied to physical layer security, where the secrecy performance was analyzed in terms of average secrecy capacity, secrecy outage probability, and secrecy energy efficiency under correlated fading channels \cite{10694739}. The movable antenna (MA) further allows antenna positions to be adjusted in a continuous region. By optimizing the positions of transmit and receive antennas, MA-enabled multiple-input multiple-output (MIMO) systems can reshape the channel matrix and improve channel capacity \cite{10243545}. Field-response-based modeling has also shown that MA can exploit spatial channel variations to improve channel gain and outage performance compared with fixed-position antennas \cite{10318061}. Besides position-reconfigurable antennas, the rotatable antenna (RA) has been proposed to adjust the boresight directions of directional antennas. An overview of RA-enabled communication and sensing was provided in \cite{11222668}, where the potential benefits of RA in beam alignment, interference management, and sensing coverage were discussed. The RA-enabled uplink communication model was further developed in \cite{11427014}, where receive beamforming and antenna boresight directions were jointly optimized to improve system performance. These studies show the value of antenna-position and antenna-orientation flexibility in wireless communications. However, RIS still suffers from cascaded channel loss due to passive reflection. FAS and MA can exploit local spatial variations, but their implementation usually requires port switching or mechanical antenna movement at the transceiver side. RA provides orientation flexibility, but it mainly relies on boresight adjustment while the antenna positions remain fixed. 
For UAV-assisted low-altitude communications, these limitations motivate the development of more flexible antenna architectures that can provide favorable link geometry and adapt to dynamic deployment environments.

Recently, the pinching antenna system (PAS) has been proposed as a flexible-antenna architecture to overcome some limitations of conventional reconfigurable wireless systems \cite{10945421}. The concept and prototype of PAS were first demonstrated by NTT DOCOMO in 2022 \cite{1111}. By using dielectric waveguides as transmission media, PASs allow pinching antennas (PAs) to be activated at different positions along the dielectric waveguides by attaching separate dielectric elements \cite{10896748}, \cite{11180028}. This mechanism enables flexible antenna deployment and helps establish short-range LoS links. In contrast to architectures with fixed antenna locations, PAs can be added, removed, or repositioned according to communication demands and channel conditions. 
Such flexibility makes PAS a promising architecture for UAV-assisted low-altitude communications, where both coverage regions and link conditions may vary.
Recently, the authors in \cite{131313} investigated a vertically deployed PAS for UAV downlink communications and derived outage probability and ergodic-rate expressions for UAVs uniformly distributed within a three-dimensional (3D) region.

UAV-assisted low-altitude communications also face energy constraints due to the limited onboard battery capacity of UAVs.
Wireless-powered communication (WPC), enabled by wireless power transfer (WPT) and radio-frequency (RF) energy harvesting (EH), provides a potential solution for energy-constrained devices \cite{Ju2014WPC,Zhong2015WPC}.
In WPC systems, devices first harvest energy from dedicated sources and then transmit information in separate energy transfer (ET) and information transmission (IT) phases. By introducing WPC, the dependence on frequent battery replacement or recharging can be reduced, while system throughput and device lifetime can be improved compared with conventional battery-powered systems \cite{9455139}, \cite{10412001}.

Recent works have further explored the integration of WPC with reconfigurable wireless architectures. For example, a reliable and secure WPC system assisted by a hybrid active-passive dual-RIS architecture was investigated in \cite{11419081}, where the outage probability, intercept probability, and their asymptotic behaviors were analyzed. A self-sustainable active metasurface was proposed in \cite{11400676}, where EH was used to support active signal enhancement and the reliability and security performance metrics were analyzed. More recently, a wireless-powered PAS was studied in \cite{11693971}, where closed-form outage probability and average rate expressions were derived for both lossy and lossless waveguides. 
These studies demonstrate the potential of integrating WPC with reconfigurable wireless architectures, including PASs with horizontally deployed waveguides.
\subsection{Motivation and Contributions}
Previous studies on PAS have mainly investigated rate optimization, robust resource allocation, array-gain characterization, PAS-assisted multi-user transmission, and UAV delivery applications \cite{11417748,11342384,10981775,11300296,11050939}. Recent works have further investigated LoS blockage, environment division multiple access, and discrete pinching locations in practical PAS implementations \cite{11036558,11488474,11414084}.
These studies have demonstrated the potential of PAS to improve communication performance through flexible PA placement along dielectric waveguides.
The main motivations for this work are summarized as follows:
1) Existing PAS studies have mainly considered horizontally deployed dielectric waveguides, while vertical waveguide deployment has also been investigated recently. However, these two deployment directions have generally been studied separately. Combining vertical and horizontal waveguide sections provides additional flexibility in PA placement and extends the range of possible waveguide configurations.
2) PA positions can be adjusted according to user locations, whereas the waveguides remain fixed after installation. Therefore, waveguide deployment needs to account for users distributed throughout the service region rather than a single user location.
3) For energy-constrained UAVs, reliable uplink communication requires not only a suitable communication link but also sufficient energy for transmission. PAS allows the positions used for wireless energy delivery and information reception to be adjusted according to the UAV location, providing a way to support wireless-powered UAV communications.
Based on these considerations, we investigate the reliability and waveguide deployment of PAS-aided UAV communications with joint vertical-horizontal waveguides. 
The main contributions of this paper are summarized as follows.
\begin{itemize}
\item We investigate PAS-aided UAV communications with joint vertical-horizontal dielectric waveguides. Two waveguides, each consisting of connected vertical and horizontal sections, are employed to support ET and IT for an energy-constrained UAV. We consider the front-side and rooftop scenarios, representing ultra-low-altitude UAV communications in front of buildings and low-altitude UAV communications above rooftops, respectively. For each scenario, we determine the PA positions along the corresponding waveguide sections that minimize the free-space propagation distances to the UAV.

\item We analyze the outage performance in both scenarios under a 3D random UAV location model and derive closed-form expressions for outage probability. The analysis shows that, under the adopted equivalent waveguide transmission model, PA adjustment removes the dependence of the received signal-to-noise ratio (SNR) on the UAV altitude in the front-side scenario and on the horizontal UAV coordinate along the waveguides in the rooftop scenario.

\item We determine the optimal separation between the two waveguides by minimizing the maximum product of the squared PA-to-UAV distances over the UAV service region. A closed-form separation expression is derived, showing that the optimal separation depends on the service-region geometry and can be either zero or nonzero. Under the adopted equivalent waveguide transmission and linear energy-harvesting models, the optimal waveguide separation also minimizes the PS transmit power required to achieve zero outage. Furthermore, we characterize the near-threshold outage probability behavior and derive two scaling laws with exponents of $2$ and $3/2$, depending on the worst-case UAV locations.

\item Numerical results validate the derived OP expressions and the analytical waveguide-separation design, and confirm the near-threshold scaling laws. The results show that: 1) The proposed PAS improves the reliability of wireless-powered uplink communication for UAVs distributed across the service region, with lower outage probability than the discrete PAS, fixed PAS, and direct PS/AP benchmarks under the same reference deployment conditions. 2) Enlarging the UAV deployment region increases the outage probability along the dimensions that remain in the optimized propagation distances, while the outage probability is independent of the building height in the front-side scenario and the horizontal deployment range along the waveguides in the rooftop scenario under the adopted model. 3) Optimizing the waveguide separation reduces the transmit power required for zero outage, while the optimal ET time allocation is determined by the target codeword rate under the adopted model. 4) Greater waveguide transmission loss increases the required transmit power but does not change the optimal waveguide separation under the adopted model.
\end{itemize}
\subsection{Organization and Notations}
The rest of this paper is organized as follows. Section~II presents the system model of the PAS-aided UAV communications with joint vertical-horizontal waveguides, including the UAV deployment scenarios, channel model, and signal model. Section~III analyzes the outage probability in the front-side and rooftop scenarios. Section~IV investigates the waveguide deployment optimization and reliability characterization, including the waveguide separation design, the zero-outage transmit-power threshold, and the geometric reliability scaling. Section~V presents numerical results to validate the theoretical analysis and evaluate the performance of the proposed PAS. Finally, Section~VI concludes this paper.

Scalars are denoted by italic letters, and vectors are denoted by boldface letters.
The absolute value and Euclidean norm are indicated by $\left | \cdot  \right | $ and $\left \| \cdot  \right \| $, respectively. The notation $\Pr[\cdot]$ denotes probability, $(\cdot )^{+} \triangleq \max(\cdot ,0)$, and $\mathbb{E}[\cdot]$ denotes statistical expectation. In addition, $\mathcal{U}[a,b]$ represents the uniform distribution over $[a,b]$. To enhance readability, Table~\ref{tab3} summarizes the symbols and definitions of key parameters.
\begin{table}[!htbp]
\caption{Summary of Symbols}
\label{tab3}
\centering
\footnotesize
\renewcommand{\arraystretch}{1.12}
\setlength{\tabcolsep}{4.5pt}
\begin{tabular}{
|>{\centering\arraybackslash}m{0.24\columnwidth}|
 m{0.66\columnwidth}|}
\hline
\textbf{Symbol} & \textbf{Description} \\
\hline
$\boldsymbol{\psi}_m=(x_m,y_m,z_m)$
& UAV position \\
\hline

$D_x,D_y$ & UAV deployment ranges along the $x$- and $y$-axes \\
\hline

$h$ & Building height \\
\hline

$H$ & Maximum UAV altitude \\
\hline

$L$ & Waveguide separation distance \\
\hline

$L^*$
& Optimal waveguide separation distance \\
\hline

$T$
& Duration of one transmission frame \\
\hline

$\tau$
& Time allocation factor \\
\hline

$P_s,E_t$
& PS transmit power and ET energy \\
\hline

$E_u,P_u$
& Harvested energy and UAV transmit power \\
\hline

$P_t,\rho_t$
& Effective transmit-power parameter and its noise-normalized value \\
\hline

$\eta$
& Energy conversion efficiency \\
\hline

$\sigma^2$
& Noise power at the AP \\
\hline

$g_i,h_i$ 
& Intra-waveguide and PA-$i$-to-UAV channel coefficients \\
\hline

$\beta$
& Path loss at a reference distance of 1 m \\
\hline

$\ell _i^{\mathrm{wg}}$ 
& Propagation length along the $i$-th waveguide \\
\hline

$\kappa_i\left (  \ell _i^{\mathrm{wg}}\right )$
& Distance-dependent power transmission factor of the $i$-th waveguide \\
\hline

$\overline{\kappa}_i $
&  Equivalent average power transmission factor used in analytical derivations \\
\hline

$\alpha_i$
& Attenuation coefficient of the $i$-th waveguide (dB/m) \\
\hline

$\lambda_g$
& Guided wavelength \\
\hline

$R,\epsilon$
& Target codeword rate and SNR threshold \\
\hline

$\chi$
& Distance-product threshold \\
\hline

$D(r,y_m)$
& Product of squared PA-to-UAV distances \\
\hline

$D_{\max}(L)$
& Maximum squared-distance product \\
\hline

$P_s^{\mathrm th}(L)$
& Transmit-power threshold for satisfying the target codeword rate at all UAV locations \\
\hline

$\delta $
& Normalized transmit-power gap \\
\hline

$X$
& Orthogonal geometric dimension \\
\hline
\end{tabular}


\end{table}

\section{System Model}
\subsection{System Description}
\begin{figure}[t]
   \centering
   \includegraphics[width=0.9\columnwidth]{"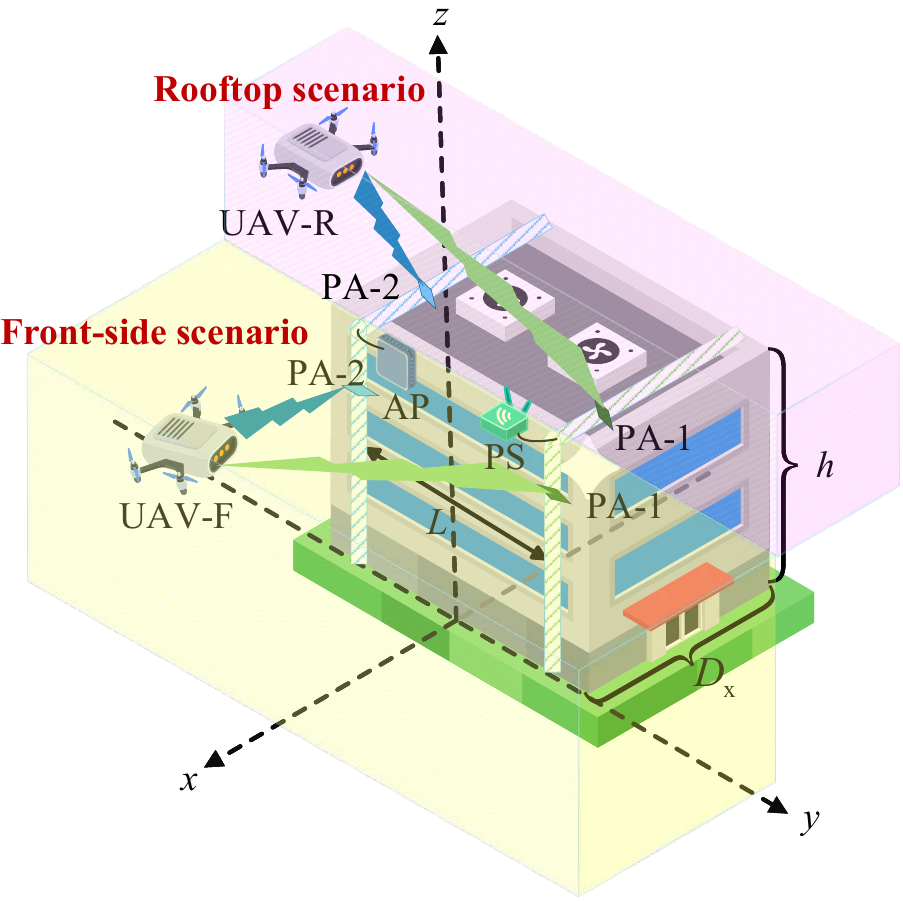"}
    \caption{System model of PAS-aided UAV communication with joint vertical-horizontal waveguides.}
    \label{fig1}
\end{figure}

As shown in Fig.~\ref{fig1}, we consider a PAS-aided UAV communication scenario with joint vertical-horizontal dielectric waveguides, consisting of a power station (PS), an access point (AP), a cuboid building and an energy-constrained UAV that first harvests energy from the PS and then transmits information to the AP.
Each transmission frame of duration $T$ consists of an ET phase of duration $\tau T$ and an IT phase of duration $(1-\tau)T$, where $0<\tau<1$.
The building is modeled as a cuboid with width $D_x$, length $D_y$, and height $h$. 
We adopt a 3D Cartesian coordinate system to represent key elements.
In this paper, the $y$-axis is parallel to the line connecting the PS and AP, with the positive direction pointing toward the PS. The $x$-axis lies on the ground plane and is perpendicular to the $y$-axis, while the $z$-axis points vertically upward. 

Two dielectric waveguides are deployed for ET from the PS and IT to the AP, respectively.
The separation between the two waveguides along the $y$-axis is denoted by $L$, where $0\leq L\leq D_y$.
Each waveguide consists of a vertical section mounted on the building facade and a horizontal section deployed on the rooftop. The vertical section extends along the $z$-axis over the building height $h$, while the horizontal section extends from its upper end along the negative $x$-axis over a length of $D_x$.
The PS and AP are located at the junctions of the vertical and horizontal sections of their respective waveguides. The corresponding waveguide feeding points are given by $\boldsymbol{\psi}_p=(0,\frac{L}{2},h)$ and $\boldsymbol{\psi}_a=(0,-\frac{L}{2},h)$, respectively.
Each waveguide is equipped with a single PA, denoted by PA-1 on the PS side and PA-2 on the AP side. Both PAs can be adjusted along the connected vertical and horizontal sections of their respective waveguides. 
The PA positions are denoted by $\boldsymbol{\psi}_i^{\mathrm{pin}}$, $i\in\{1,2\}$, where $\boldsymbol{\psi}_1^{\mathrm{pin}}=(x^{\mathrm{pin}}_1,\frac{L}{2},z^{\mathrm{pin}}_1)$ and $\boldsymbol{\psi}_2^{\mathrm{pin}}=(x^{\mathrm{pin}}_2,-\frac{L}{2},z^{\mathrm{pin}}_2)$. The feasible coordinates satisfy either $x_i^{\mathrm{pin}}=0$ and $0\leq z_i^{\mathrm{pin}}\leq h$ on the vertical section, or $-D_x\leq x_i^{\mathrm{pin}}\leq 0$ and $z_i^{\mathrm{pin}}=h$ on the horizontal section.
The PA positions are adjusted according to the UAV location to reduce the free-space propagation distances between the UAV and the PAs during the ET and IT phases.
In this work, the PA positions are assumed to be continuously adjustable along the waveguides. Other PA activation schemes include discrete activation, where PAs are selected from a set of fixed candidate positions, and semi-continuous activation, where PA positions can be adjusted within limited ranges along the waveguides \cite{11414084,13579}. 
This idealized model simplifies the analysis and provides a performance upper bound for discrete and semi-continuous PA activation under the same system conditions.

In particular, we consider two UAV deployment scenarios, namely, the front-side scenario and the rooftop scenario. 
For notational convenience, the UAV in the front-side scenario and the UAV in the rooftop scenario are referred to as UAV-F and UAV-R, respectively.
Let the UAV position be denoted by $\boldsymbol{\psi}_m=(x_m,y_m,z_m)$.
The UAV position is modeled as random across deployment realizations but is assumed to remain fixed during each transmission frame. Its location is assumed to be known at the beginning of each frame, allowing the PA positions to be adjusted accordingly. The selected PA positions remain fixed during both the ET and IT phases.
The analysis assumes that UAV localization, position feedback, and PA adjustment are completed before the ET phase, without accounting for their delays, energy costs, or positioning errors. It therefore characterizes frame-wise PA placement rather than continuous tracking of a moving UAV.
To characterize the communication performance over the UAV deployment regions without considering specific flight trajectories, the UAV coordinates are assumed to be independently and uniformly distributed over their respective ranges. In both scenarios, $y_m\sim\mathcal{U}[-D_y/2,D_y/2]$. The two deployment scenarios are described as follows.
\begin{itemize}
\item \textbf{Front-side scenario:} The vertical dielectric waveguides mounted on the building facade support ultra-low-altitude UAV communications in front of the building. UAV-F is located in the \textit{light yellow} region shown in Fig.~\ref{fig1}, with $x_m\sim\mathcal{U}[0,D_x]$ and $z_m\sim\mathcal{U}[0,h]$. The PAs are adjusted along the vertical waveguides according to the UAV-F location.

\item \textbf{Rooftop scenario:} For low-altitude UAV communications above the building, the horizontal dielectric waveguides on the rooftop allow PA adjustment along the $x$-axis. The deployment region of UAV-R is shaded \textit{light purple} in Fig.~\ref{fig1}, where $x_m\sim\mathcal{U}[-D_x,0]$ and $z_m\sim\mathcal{U}[h,H]$.
\end{itemize}
Here, $H$ denotes the upper bound of the UAV altitude, with $H>h$, and $D_y$ denotes the maximum allowable deployment range of the UAV along the $y$-axis.
\subsection{Channel Model}
During the downlink ET phase, the energy signal from the PS propagates along the PS-side waveguide and is radiated by PA-1 toward the UAV. During the uplink IT phase, the information signal transmitted by the UAV is received by PA-2 and forwarded to the AP through the AP-side waveguide. The signal propagation consists of two parts, i.e., transmission along the dielectric waveguides and wireless propagation between the PAs and the UAV.

Signal propagation along a dielectric waveguide introduces power loss that depends on the waveguide properties and the propagation length \cite{10976621,11267231,11169486}. 
Let $\ell _i^{\mathrm{wg}}$ denote the propagation length measured along the $i$-th dielectric waveguide from its feeding point to PA-$i$.
According to the deployment in Fig.~\ref{fig1}, $\ell _i^{\mathrm{wg}}=\left | z_i^{\mathrm{pin}}-h \right | $ in the front-side scenario, whereas $\ell _i^{\mathrm{wg}}=\left |   x_i^{\mathrm{pin}}\right |$ in the rooftop scenario. 
The waveguide power transmission factor $\kappa_i(\ell_i^{\mathrm{wg}})$ is modeled as
\begin{equation}
\kappa_i(\ell_i^{\mathrm{wg}})=10^{-\frac{\alpha_i\ell_i^{\mathrm{wg}}}{10}},
\end{equation}
where $\alpha_i$ denotes the attenuation coefficient of the dielectric waveguide in dB/m. The lossless case corresponds to $\alpha_i=0$ and $\kappa_i(\ell_i^{\mathrm{wg}})=1$.
Since the propagation length depends on the PA position, the waveguide loss varies accordingly. 
To focus on PA deployment geometry, the position-dependent waveguide transmission factor is approximated by an equivalent average value $\overline{\kappa}_i$, i.e., $\kappa_i(\ell_i^{\mathrm{wg}})\approx\overline{\kappa}_i$. This approximation accounts for waveguide transmission loss while neglecting its dependence on the PA position.
Accordingly, the intra-waveguide channel coefficient is expressed as
\begin{equation}
   \label{gi}
    g_i= \sqrt{\overline{\kappa}_i} \mathrm{e}^{-\mathrm{j}\frac{2\pi}{\lambda_g} \ell _i^{\mathrm{wg}}},
\end{equation}
where $\lambda_g=\lambda/n_{\mathrm{eff}}$ denotes the guided wavelength of the waveguide, $\lambda=c/f_c$ is the free-space wavelength, $c$ is the speed of light, $f_c$ is the carrier frequency, $n_{\mathrm{eff}}$ is the effective refractive index of the waveguide, and $\mathrm{j}$ is the imaginary unit. The phase term is determined by the propagation length along the waveguide.

The wireless links between the PAs and the UAV are modeled as free-space LoS channels.
This assumption is motivated by the propagation conditions of the considered UAV scenarios and the flexible PA placement provided by PAS. First, UAVs may experience less blockage than ground terminals, particularly when operating above nearby obstacles \cite{24682}. In the front-side scenario, the PAs are mounted on the building facade facing the UAV, while in the rooftop scenario, they are placed on the rooftop below the UAV. Under the considered geometry, the building itself does not obstruct the direct PA-to-UAV links. Second, the PA positions can be adjusted along the waveguides, providing more opportunities to establish direct links.
In addition, small-scale fading, non-line-of-sight (NLoS) propagation, and random blockage are not considered in the analysis.\footnote{To focus on the propagation geometry of the ET and IT links, only the direct propagation path is retained in the channel model. Reflected and scattered components, which may introduce small-scale fading and NLoS propagation, are neglected. In addition, the direct PA-to-UAV links are assumed to remain unblocked by surrounding obstacles, so random blockage is not modeled. Modeling and analyzing these effects to better reflect practical propagation conditions in PAS-aided UAV communications will be an important direction for future research.}
The free-space channel coefficient between PA-$i$ and the UAV is given by
\begin{equation}
h_i =
\frac{\sqrt{\beta} \mathrm{e}^{-\mathrm{j}\frac{2\pi}{\lambda}
\left\|\boldsymbol{\psi}_m-\boldsymbol{\psi}_i^{\mathrm{pin}}\right\|}}
{\left\|\boldsymbol{\psi}_m-\boldsymbol{\psi}_i^{\mathrm{pin}}\right\|},
\end{equation}
where $\beta=(\lambda/(4\pi))^2$ denotes the path loss at a reference distance of 1 m. 
\subsection{Signal Model}
Recall that the UAV harvests energy from the PS during the ET phase. We adopt a linear EH model, assuming that the energy harvester operates in its non-saturation region. The energy harvested by the UAV is given by
\begin{align}
    \label{Eu}
    E_{u} = \eta E_{t} \left| h_{1} g_{1} \right|^{2}=\frac{\eta \beta E_{t} \overline{\kappa}_{1}}{\left\| \boldsymbol{\psi}_{m} - \boldsymbol{\psi}_{1}^{\mathrm{pin}} \right\|^{2}} , 
\end{align}
where $E_t=\tau T P_s$ is the energy transmitted by the PS during the ET phase, $P_s$ is the PS transmit power, and $\eta$ is the energy conversion efficiency.
Assuming that all harvested energy is used for uplink information transmission, the UAV transmit power during the IT phase is given by
\begin{equation}
P_u =
\frac{E_u}{(1-\tau)T}
=
\frac{\beta \overline{\kappa}_{1}P_t}
{\left\|\boldsymbol{\psi}_{m} - \boldsymbol{\psi}_{1}^{\mathrm{pin}} \right\|^2},
\end{equation}
where $P_t=\frac{\tau}{1-\tau}\eta P_s$. The received signal at the AP is expressed as
\begin{equation}
y_a=\sqrt{P_u}g_2h_2s+w_\mathrm{n},
\end{equation}
where $s$ denotes the information symbol transmitted by the UAV with $\mathbb{E}[|s|^2]=1$, and $w_\mathrm{n}$ is the additive white Gaussian noise (AWGN) with zero mean and variance $\sigma^2$ at the AP. 
We assume ideal channel state information (CSI) at the AP. Although CSI acquisition can be challenging in practice, recent studies have investigated methods tailored to PAS that can help address this limitation \cite{24684}.\footnote{We consider a single-UAV, noise-limited system without external interference, CSI estimation errors, or hardware impairments. Incorporating these effects and the time and energy costs of PA adjustment into the performance analysis remains an important direction for future research.} The resulting SNR at the AP is given by
\begin{align}
	\label{SNR_a}
	\mathrm{SNR}_{a}  = \frac{ \beta^{2} \rho_{t}\overline{\kappa}_{1}\overline{\kappa}_{2} }{\left\| \boldsymbol{\psi}_{m} - \boldsymbol{\psi}_{1}^{\mathrm{pin}} \right\|^{2} \left\| \boldsymbol{\psi}_{2}^{\mathrm{pin}} - \boldsymbol{\psi}_{m} \right\|^{2}},
\end{align}
where $\rho_{t}=\frac{P_t}{\sigma^2}$.
\section{Performance Analysis}
In this section, we analyze the outage performance of the proposed PAS-aided UAV communication scheme, in which the front-side scenario and the rooftop scenario are considered separately. For each scenario, the PA positions are adjusted to minimize the product of the free-space PA-to-UAV link distances in the ET and IT phases, and the corresponding closed-form outage probability expressions are derived.

For both scenarios, an outage event occurs when the instantaneous link capacity is lower than the target codeword rate, and then the outage probability is mathematically denoted as
\begin{align}
	\label{P_out}
	P_{\mathrm out} = \Pr [ (1 - \tau) \log_{2} (1 + \mathrm{SNR}_{a}) < R ],
\end{align}
where $R$ denotes the target codeword rate.
\subsection{The Front-side Scenario}
In this subsection, we consider the front-side scenario, where the UAV-F is located in front of the building. The two PAs are adjusted to the path-loss-minimizing positions, i.e., $\boldsymbol{\psi}_1^{\mathrm{pin},A}=(0,L/2,z_m)$ and $\boldsymbol{\psi}_2^{\mathrm{pin},A}=(0,-L/2,z_m)$. Although this placement minimizes the free-space propagation distances, outage may still occur due to the random UAV location.

\begin{proposition}
\label{proposition1}
The closed-form outage probability expressions for the front-side scenario are given in Table~\ref{tab1}, where $\chi=\beta^2\rho_t\overline{\kappa}_1\overline{\kappa}_2/\epsilon$, $\epsilon=2^{R/(1-\tau)}-1$, $\varpi_k=\cos((2k-1)\pi/(2K))$, $\theta(y)=\sqrt{\chi+L^2y^2}-y^2-L^2/4$, $a=\sqrt{(L^2/4-\sqrt{\chi})^+}$, $b=\sqrt{L^2/4+\sqrt{\chi}}$, $c_0=\sqrt{(L^2/4-D_x^2-\sqrt{\chi-D_x^2L^2})^+}$, $c_1=\sqrt{L^2/4-D_x^2+\sqrt{\chi-D_x^2L^2}}$, and $K$ is the number of Gauss-Chebyshev quadrature (GCQ) nodes.
The last two quantities are defined when $\mathcal C_{A,1}$ holds, where $\mathcal C_{A,1}$ denotes the joint condition $\chi>D_x^2L^2$ and $L^2/4-D_x^2+\sqrt{\chi-D_x^2L^2}>0$.
The complementary case is denoted by $\mathcal C_{A,0}$.
The mapped nodes are $\varphi_{k,1}=(D_y/2-a)\varpi_k/2+(D_y/2+a)/2$, $\varphi_{k,2}=(b-a)\varpi_k/2+(b+a)/2$, $\varphi_{k,3}=(b-c_1)\varpi_k/2+(b+c_1)/2$, $\varphi_{k,4}=(D_y/2-c_1)\varpi_k/2+(D_y/2+c_1)/2$, and $\varphi_{k,5}=(c_0-a)\varpi_k/2+(c_0+a)/2$.
\end{proposition}
\begin{proof}
See Appendix~\ref{Proof of Proposition 1}.
\end{proof}

\begin{table*}[t]
\centering
\caption{Conditions and closed-form expressions for the outage probability $P_{\mathrm out}$ in the front-side scenario.}
\label{tab1}
\renewcommand{\arraystretch}{1.12}
\footnotesize
\begin{tabular}{@{}p{0.285\textwidth}||p{0.675\textwidth}@{}}
\hline\hline
\textbf{Conditions} & \textbf{The Closed-form Expressions}\\
\hline\hline
$\frac{D_y}{2}\le a$ & $1$ \\
\hline
$\mathcal C_{A,0},\quad a<\frac{D_y}{2}\le b$ & $\frac{2a}{D_y}+\frac{\pi(D_y-2a)}{2KD_y}\sum_{k=1}^K\sqrt{1-\varpi_k^2}\left(1-\frac{\sqrt{\theta(\varphi_{k,1})}}{D_x}\right)$ \\
\hline
$\mathcal C_{A,0},\quad \frac{D_y}{2}>b$ & $1+\frac{2(a-b)}{D_y}+\frac{\pi (b-a)}{KD_y}\sum_{k=1}^K\sqrt{1-\varpi_k^2}\left(1-\frac{\sqrt{\theta(\varphi_{k,2})}}{D_x}\right)$ \\
\hline
$\mathcal C_{A,1},\quad a<\frac{D_y}{2}\le c_0$ & $\frac{2a}{D_y}+\frac{\pi(D_y-2a)}{2KD_y}\sum_{k=1}^K\sqrt{1-\varpi_k^2}\left(1-\frac{\sqrt{\theta(\varphi_{k,1})}}{D_x}\right)$ \\
\hline
$\mathcal C_{A,1},\quad c_0>0,\quad c_0<\frac{D_y}{2}\le c_1$ & $\frac{2a}{D_y}+\frac{\pi (c_0-a)}{KD_y}\sum_{k=1}^K\sqrt{1-\varpi_k^2}\left(1-\frac{\sqrt{\theta(\varphi_{k,5})}}{D_x}\right)$ \\
\hline
$\mathcal C_{A,1},\quad c_1<\frac{D_y}{2}\le b$ & $\begin{aligned}[t] \frac{2a}{D_y}+\frac{\pi (c_0-a)}{KD_y}\sum_{k=1}^K\sqrt{1-\varpi_k^2}\left(1-\frac{\sqrt{\theta(\varphi_{k,5})}}{D_x}\right)+\frac{\pi(D_y-2c_1)}{2KD_y}\sum_{k=1}^K\sqrt{1-\varpi_k^2}\left(1-\frac{\sqrt{\theta(\varphi_{k,4})}}{D_x}\right)\end{aligned}$ \\
\hline
$\mathcal C_{A,1},\quad \frac{D_y}{2}>b$ & $\begin{aligned}[t] 1+\frac{2(a-b)}{D_y}+\frac{\pi (c_0-a)}{KD_y}\sum_{k=1}^K\sqrt{1-\varpi_k^2}\left(1-\frac{\sqrt{\theta(\varphi_{k,5})}}{D_x}\right)+\frac{\pi (b-c_1)}{KD_y}\sum_{k=1}^K\sqrt{1-\varpi_k^2}\left(1-\frac{\sqrt{\theta(\varphi_{k,3})}}{D_x}\right)\end{aligned}$ \\
\hline
$\mathcal C_{A,1},\quad c_0=0,\quad \frac{D_y}{2}\le c_1$ & $0$ \\
\hline
\hline
\end{tabular}
\end{table*}
\begin{table*}[t]
\centering
\caption{Conditions and closed-form expressions for the outage probability $P_{\mathrm out}$ in the rooftop scenario.}
\label{tab2}
\renewcommand{\arraystretch}{1.12}
\footnotesize
\begin{tabular}{@{}p{0.285\textwidth}||p{0.675\textwidth}@{}}
\hline\hline
\textbf{Conditions} & \textbf{The Closed-form Expressions}\\
\hline\hline
$\frac{D_y}{2}\le a$ & $1$ \\
\hline
$\mathcal C_{B,0},\quad a<\frac{D_y}{2}\le b$ & $\frac{2a}{D_y}+\frac{\pi(D_y-2a)}{2KD_y}\sum_{k=1}^K\sqrt{1-\varpi_k^2}\left(1-\frac{\sqrt{\theta(\phi_{k,1})}}{H-h}\right)$ \\
\hline
$\mathcal C_{B,0},\quad \frac{D_y}{2}>b$ & $1+\frac{2(a-b)}{D_y}+\frac{\pi (b-a)}{KD_y}\sum_{k=1}^K\sqrt{1-\varpi_k^2}\left(1-\frac{\sqrt{\theta(\phi_{k,2})}}{H-h}\right)$ \\
\hline
$\mathcal C_{B,1},\quad a<\frac{D_y}{2}\le d_0$ & $\frac{2a}{D_y}+\frac{\pi(D_y-2a)}{2KD_y}\sum_{k=1}^K\sqrt{1-\varpi_k^2}\left(1-\frac{\sqrt{\theta(\phi_{k,1})}}{H-h}\right)$ \\
\hline
$\mathcal C_{B,1},\quad d_0>0,\quad d_0<\frac{D_y}{2}\le d$ & $\frac{2a}{D_y}+\frac{\pi (d_0-a)}{KD_y}\sum_{k=1}^K\sqrt{1-\varpi_k^2}\left(1-\frac{\sqrt{\theta(\phi_{k,5})}}{H-h}\right)$ \\
\hline
$\mathcal C_{B,1},\quad d<\frac{D_y}{2}\le b$ & $\begin{aligned}[t] \frac{2a}{D_y}+\frac{\pi (d_0-a)}{KD_y}\sum_{k=1}^K\sqrt{1-\varpi_k^2}\left(1-\frac{\sqrt{\theta(\phi_{k,5})}}{H-h}\right) +\frac{\pi(D_y-2d)}{2KD_y}\sum_{k=1}^K\sqrt{1-\varpi_k^2}\left(1-\frac{\sqrt{\theta(\phi_{k,4})}}{H-h}\right)\end{aligned}$ \\
\hline
$\mathcal C_{B,1},\quad \frac{D_y}{2}>b$ & $\begin{aligned}[t] 1+\frac{2(a-b)}{D_y}+\frac{\pi (d_0-a)}{KD_y}\sum_{k=1}^K\sqrt{1-\varpi_k^2}\left(1-\frac{\sqrt{\theta(\phi_{k,5})}}{H-h}\right)+\frac{\pi (b-d)}{KD_y}\sum_{k=1}^K\sqrt{1-\varpi_k^2}\left(1-\frac{\sqrt{\theta(\phi_{k,3})}}{H-h}\right)\end{aligned}$ \\
\hline
$\mathcal C_{B,1},\quad d_0=0,\quad \frac{D_y}{2}\le d$ & $0$ \\
\hline
\hline
\end{tabular}
\end{table*}
\subsection{The Rooftop Scenario}
In this subsection, we consider the rooftop scenario, where the UAV-R operates above the building. The two PAs are adjusted to the path-loss-minimizing positions, i.e., $\boldsymbol{\psi}_1^{\mathrm{pin},B}=(x_m,L/2,h)$ and $\boldsymbol{\psi}_2^{\mathrm{pin},B}=(x_m,-L/2,h)$. Although this placement minimizes the free-space propagation distances, outage may still occur due to the random UAV location.

\begin{proposition}
\label{proposition2}
The closed-form outage probability expressions for the rooftop scenario are given in Table~\ref{tab2}, where $d_0=\sqrt{(L^2/4-(H-h)^2-\sqrt{\chi-(H-h)^2L^2})^+}$ and $d=\sqrt{L^2/4-(H-h)^2+\sqrt{\chi-(H-h)^2L^2}}$.
The last two quantities are defined when $\mathcal C_{B,1}$ holds, where $\mathcal C_{B,1}$ denotes the joint condition $\chi>(H-h)^2L^2$ and $L^2/4-(H-h)^2+\sqrt{\chi-(H-h)^2L^2}>0$.
The complementary case is denoted by $\mathcal C_{B,0}$.
The mapped nodes are $\phi_{k,1}=(D_y/2-a)\varpi_k/2+(D_y/2+a)/2$, $\phi_{k,2}=(b-a)\varpi_k/2+(b+a)/2$, $\phi_{k,3}=(b-d)\varpi_k/2+(b+d)/2$, $\phi_{k,4}=(D_y/2-d)\varpi_k/2+(D_y/2+d)/2$, and $\phi_{k,5}=(d_0-a)\varpi_k/2+(d_0+a)/2$.
\end{proposition}
\begin{proof}
See Appendix~\ref{Proof of Proposition 2}.
\end{proof}

\begin{remark}
	\label{remark1}
Proposition~\ref{proposition1} and Proposition~\ref{proposition2} show that the outage probability is independent of $z_m$ in the front-side scenario and of $x_m$ in the rooftop scenario. 
This is because the PAs are aligned with the UAV along the corresponding waveguides, removing the dependence on these coordinates in the propagation distances. Consequently, determining the PA positions requires only $z_m$ in the front-side scenario and $x_m$ in the rooftop scenario.
Although $\overline{\kappa}_1$ and $\overline{\kappa}_2$ affect the received SNR, they do not change the geometric relationship between the UAV and PAs under the considered model. 
\end{remark}
\section{Waveguide Deployment Optimization and Reliability Characterization}
This section investigates the waveguide separation design and the corresponding reliability characteristics of the proposed PAS-aided UAV communication scheme. According to~\eqref{SNR_a}, the received SNR is affected by the product of the squared distances from the UAV to the two PAs. Therefore, we first optimize the waveguide separation distance by minimizing the maximum squared-distance product over the UAV deployment region. Then, the transmit-power threshold required to achieve zero outage is derived, followed by the analysis of the near-threshold outage behavior.
\subsection{Waveguide Separation Design}
Unlike the PA positions, which are adjusted according to the UAV location, the waveguide separation $L$ is fixed for a given deployment. After PA adjustment, the front-side and rooftop scenarios share the same form of the squared-distance product and can be analyzed using a unified expression.
Let $r=x_m$ and $X=D_x$ in the front-side scenario. For the rooftop scenario, let $r=z_m-h$ and $X=H-h$. Hence, $0\leq r\leq X$ holds for both scenarios.
For a given $L$, the squared-distance product can be written as
\begin{equation}
\begin{aligned}
D(r,y_m)
&=\left[r^2+\left(y_m-\frac{L}{2}\right)^2\right]
  \left[r^2+\left(y_m+\frac{L}{2}\right)^2\right] \\
&=\left(r^2+y_m^2+\frac{L^2}{4}\right)^2-L^2y_m^2 .
\end{aligned}
\end{equation}
For $r\geq0$, we have
\begin{equation}
\frac{\partial D(r,y_m)}{\partial r}=4r\left(r^2+y_m^2+\frac{L^2}{4}\right)\geq0.
\end{equation}
Hence, the maximum value is achieved at $r=X$.
For $r=X$, $D(X,y_m)$ is convex with respect to $y_m^2$.
Therefore, its maximum over $|y_m|\leq D_y/2$ is attained either at $y_m=0$ or at $|y_m|=D_y/2$.
The two candidate worst-case squared-distance products are given by 
\begin{equation}
D_{\mathrm c}(L)=\left(X^2+\frac{L^2}{4}\right)^2,
\label{D_center}
\end{equation}
\begin{equation}
D_{\mathrm b}(L)=\left[X^2+\left(\frac{D_y-L}{2}\right)^2\right]\left[X^2+\left(\frac{D_y+L}{2}\right)^2\right],
\label{D_boundary}
\end{equation}
where $D_{\mathrm c}(L)$ corresponds to $y_m=0$ and $D_{\mathrm b}(L)$ corresponds to $|y_m|=D_y/2$. The difference between the two candidate distance products can be expressed as
\begin{equation}
D_{\mathrm b}(L)-D_{\mathrm c}(L)=\frac{D_y^2}{4}\left(2X^2+\frac{D_y^2}{4}-\frac{L^2}{2}\right).
\label{D_difference}
\end{equation}
Therefore, the maximum squared-distance product can be expressed as
\begin{equation}
D_{\max}(L)=
\begin{cases}
D_{\mathrm b}(L),
&L^2\leq 4X^2+\dfrac{D_y^2}{2},
\\[2mm]
D_{\mathrm c}(L),
&L^2>4X^2+\dfrac{D_y^2}{2}.
\end{cases}
\label{Dmax_general}
\end{equation}
\begin{proposition}
\label{proposition3}
For $0\leq L\leq D_y$, the optimal waveguide separation distance is given by
\begin{equation}
L^*=
\begin{cases}
0,
&D_y\leq 2X,
\\[1mm]
\sqrt{D_y^2-4X^2},
&2X<D_y\leq4X,
\\[1mm]
\sqrt{4X^2+\dfrac{D_y^2}{2}},
&D_y>4X.
\end{cases}
\label{L_opt_general}
\end{equation}
\end{proposition}

\begin{proof}
Let $q=L^2$. From \eqref{D_center} and \eqref{D_boundary}, $D_{\mathrm c}(\sqrt{q} )$ is increasing in $q$, whereas $D_{\mathrm b}(\sqrt{q} )$ is convex with the unconstrained minimizer $q_0=D_y^2-4X^2$. Moreover, $D_{\mathrm b}(\sqrt{q} )=D_{\mathrm c}(\sqrt{q} )$ at $q_{\mathrm c}=4X^2+D_y^2/2$. When $D_y\leq2X$, $q_0\leq0$ and both candidate worst-case products are nondecreasing over $q\geq0$, yielding $q^*=0$. When $2X<D_y\leq4X$, we have $0<q_0\leq q_{\mathrm c}$, and hence $q^*=q_0$. When $D_y>4X$, $q_0>q_{\mathrm c}$, so the minimax solution is obtained at the intersection $q^*=q_{\mathrm c}$. Using $L^*=\sqrt{q^*}$, we obtain \eqref{L_opt_general}.
This completes the proof.
\end{proof}

Proposition~\ref{proposition3} shows that the optimal waveguide separation depends on the ratio between the lateral deployment range $D_y$ and the orthogonal dimension $X$. When $D_y\leq 2X$, the orthogonal dimension is large enough that the worst-case squared-distance product grows with the waveguide separation, making the co-located waveguide configuration optimal. When $2X<D_y\leq 4X$, a nonzero waveguide separation reduces the squared-distance product at the lateral boundary. When $D_y>4X$, the optimal separation balances the two candidate worst-case locations at $y_m=0$ and $|y_m|=D_y/2$.
\begin{corollary}
\label{corollary1}
In the rooftop scenario, define the relative altitude as $\Delta z_{\max}=H-h$.
The optimal waveguide separation distance is given by
\begin{equation}
L^*=
\begin{cases}
0,
&
\Delta z_{\max}\geq\dfrac{D_y}{2},
\\[2mm]
\sqrt{
D_y^2-4\Delta z_{\max}^2
},
&
\dfrac{D_y}{4}
\leq
\Delta z_{\max}
<
\dfrac{D_y}{2},
\\[3mm]
\sqrt{
4\Delta z_{\max}^2+\dfrac{D_y^2}{2}
},
&
\Delta z_{\max}<\dfrac{D_y}{4}.
\end{cases}
\label{L_opt_rooftop}
\end{equation}
\end{corollary}

Corollary~\ref{corollary1} shows that the relative altitude $H-h$ determines the optimal waveguide separation together with $D_y$. 
A large relative altitude favors the co-located configuration, while a smaller relative altitude favors a separated configuration.
When $H-h<D_y/4$, the optimal separation balances the worst-case locations at the center and the lateral boundary of the UAV deployment region.
\subsection{Zero-Outage Transmit-Power Threshold and Geometric Reliability Scaling}
After characterizing the optimal waveguide separation distance, we further investigate the transmit-power requirement for a given waveguide separation $L$.
Under the adopted LoS channel model, the randomness in the system performance mainly arises from the UAV location. Since the UAV deployment region is bounded, the squared-distance product also has a finite maximum value. Therefore, the outage probability becomes zero when the transmit power exceeds a finite threshold. In this subsection, we derive this threshold and analyze the outage behavior when the transmit power approaches the threshold.

For both scenarios, the outage event is defined as $\mathcal{O}=\{D(r,y_m)>\chi\}$. Since $D(r,y_m)\leq D_{\max}(L)$ for every feasible UAV location, the outage event is empty when $\chi\geq D_{\max}(L)$.
\begin{proposition}
\label{proposition4}
Under the bounded UAV location model with the adopted LoS channel and linear EH models, the minimum PS transmit power required to satisfy the target codeword rate for all feasible UAV locations is given by
\begin{equation}
P_s^{\mathrm th}(L)=\frac{(1-\tau)\sigma^2\epsilon}{\eta\tau\beta^2\overline{\kappa}_{1}\overline{\kappa}_{2}}D_{\max}(L).
\label{power_threshold}
\end{equation}
Accordingly, the zero-outage condition is given by
\begin{equation}
P_{\mathrm out}=0,\qquad P_s \geq P_s^{\mathrm th}(L),
\label{pout_zero_condition}
\end{equation}
where $P_{\mathrm out}=0$ means that the target codeword rate is satisfied for all UAV locations within the considered deployment region.
\end{proposition}

\begin{proof}
From $\mathcal{O}=\{D(r,y_m)>\chi\}$, outage occurs when $D(r,y_m)>\chi$. Since $D_{\max}(L)=\max_{0\leq r\leq X,\, |y_m|\leq D_y/2}D(r,y_m)$, the outage event is empty if and only if $\chi\geq D_{\max}(L)$. Substituting $\chi=\frac{\beta^2\eta\tau P_s\overline{\kappa}_{1}\overline{\kappa}_{2}}{(1-\tau)\sigma^2\epsilon}$ and solving for $P_s$, we obtain \eqref{power_threshold}. This completes the proof.
\end{proof}

\begin{corollary}
\label{corollary2}
Based on Proposition~\ref{proposition4}, the minimum transmit-power threshold is obtained by substituting $L=L^*$ into $D_{\max}(L)$, which can be written as
\begin{equation}
P_s^{\mathrm th,*}=\frac{(1-\tau)\sigma^2}{\eta\tau\beta^2\overline{\kappa}_{1}\overline{\kappa}_{2}}\left(2^{\frac{R}{1-\tau}}-1\right)D_{\max}^*,
\label{optimal_threshold}
\end{equation}
where
\begin{equation}
D_{\max}^*=
\begin{cases}
\left(
X^2+\dfrac{D_y^2}{4}
\right)^2,
&D_y\leq2X,
\\[3mm]
X^2D_y^2,
&2X<D_y\leq4X,
\\[3mm]
\left(
2X^2+\dfrac{D_y^2}{8}
\right)^2,
&D_y>4X.
\end{cases}
\label{optimal_Dmax}
\end{equation}
\end{corollary}

Proposition~\ref{proposition4} and Corollary~\ref{corollary2} show that minimizing the worst-case squared-distance product also minimizes the transmit power required to satisfy the target codeword rate over the entire UAV deployment region. The waveguide transmission factors affect this threshold through the product $\overline{\kappa}_{1}\overline{\kappa}_{2}$, but they do not change $L^*$ under the adopted equivalent transmission-factor model.

Based on Proposition~\ref{proposition4}, define $\delta=1-P_s/P_s^{\mathrm th}(L)$, where $0<\delta\ll1$.
Since $\chi$ is proportional to $P_s$, we have $\chi=(1-\delta)D_{\max}(L)$.
\begin{proposition}
\label{proposition5}
As $P_s$ approaches $P_s^{\mathrm th}(L)$ from below, the outage probability is given by
\begin{equation}
P_{\mathrm out}=
\begin{cases}
G_{\mathrm{b}}(L)\delta^2+o(\delta^2),
&
L^2<
4X^2+\dfrac{D_y^2}{2},
\\[3mm]
G_{\mathrm{c}}(L)\delta^{3/2}
+o\left(\delta^{3/2}\right),
&
L^2\geq
4X^2+\dfrac{D_y^2}{2},
\end{cases}
\label{near_threshold_scaling}
\end{equation}
where $G_{\mathrm{b}}(L)=\frac{D_{\mathrm b}^2(L)}{8X^2D_y^2\left(X^2+\dfrac{D_y^2}{4}+\dfrac{L^2}{4}\right)\left(X^2+\dfrac{D_y^2}{4}-\dfrac{L^2}{4}\right)}$ and
$G_{\mathrm{c}}(L)=\frac{D_{\mathrm c}(L)}{3X^2D_y\sqrt{\dfrac{L^2}{2}-2X^2}}.$
\end{proposition}
\begin{proof}
See Appendix~\ref{Proof of Proposition 5}.
\end{proof}

Proposition~\ref{proposition5} shows that the outage probability follows a power-law behavior with respect to the gap between the transmit power and the finite threshold. When the worst-case locations are at $\left | y_m \right | =\frac{D_y}{2} $, the outage probability decreases quadratically with $\delta$. When the center point $y_m=0$ is also a worst-case location, the dominant scaling becomes $\delta^{3/2}$.

The exponents in~\eqref{near_threshold_scaling} are not fading diversity orders. Instead, they describe the geometric reliability scaling caused by the bounded UAV location uncertainty, and the outage probability becomes exactly zero at or above the finite threshold in~\eqref{power_threshold}. Therefore, \eqref{near_threshold_scaling} characterizes how the outage region shrinks as the transmit power approaches the threshold from below.

\begin{corollary}
\label{corollary3}
Suppose that the geometric parameters $X$, $D_y$, and $L$ are scaled by the same factor $\mu>0$, while the equivalent waveguide transmission factors $\overline{\kappa}_1$ and $\overline{\kappa}_2$ and all other system parameters remain unchanged. Then, we have
\begin{equation}
(X,D_y,L)
\rightarrow
(\mu X,\mu D_y,\mu L).
\end{equation}
Under the above geometric scaling, we have
\begin{equation}
D_{\max}
\rightarrow
\mu^4D_{\max}.
\end{equation}
The scaled transmit-power threshold can be written as
\begin{equation}
P_s^{\mathrm th}
\rightarrow
\mu^4P_s^{\mathrm th}.
\label{geometry_scaling}
\end{equation}
For the optimized waveguide separation, we have
\begin{equation}
L^*(\mu X,\mu D_y)=\mu L^*(X,D_y).
\end{equation}
Furthermore, we have
\begin{equation}
P_s^{\mathrm th,*}(\mu X,\mu D_y)=\mu^4 P_s^{\mathrm th,*}(X,D_y).
\label{optimal_geometry_scaling}
\end{equation}

The above threshold and scaling results are based on the linear EH model adopted in Section II-C. They apply when the received RF power remains within the linear operating region of the energy harvester. If EH saturation becomes significant, the transmit-power threshold needs to be evaluated using a nonlinear EH model.
\end{corollary}
\begin{figure*}[htbp]
    \centering
    \begin{subfigure}{0.49\textwidth}
        \centering
        \includegraphics[width=\linewidth]{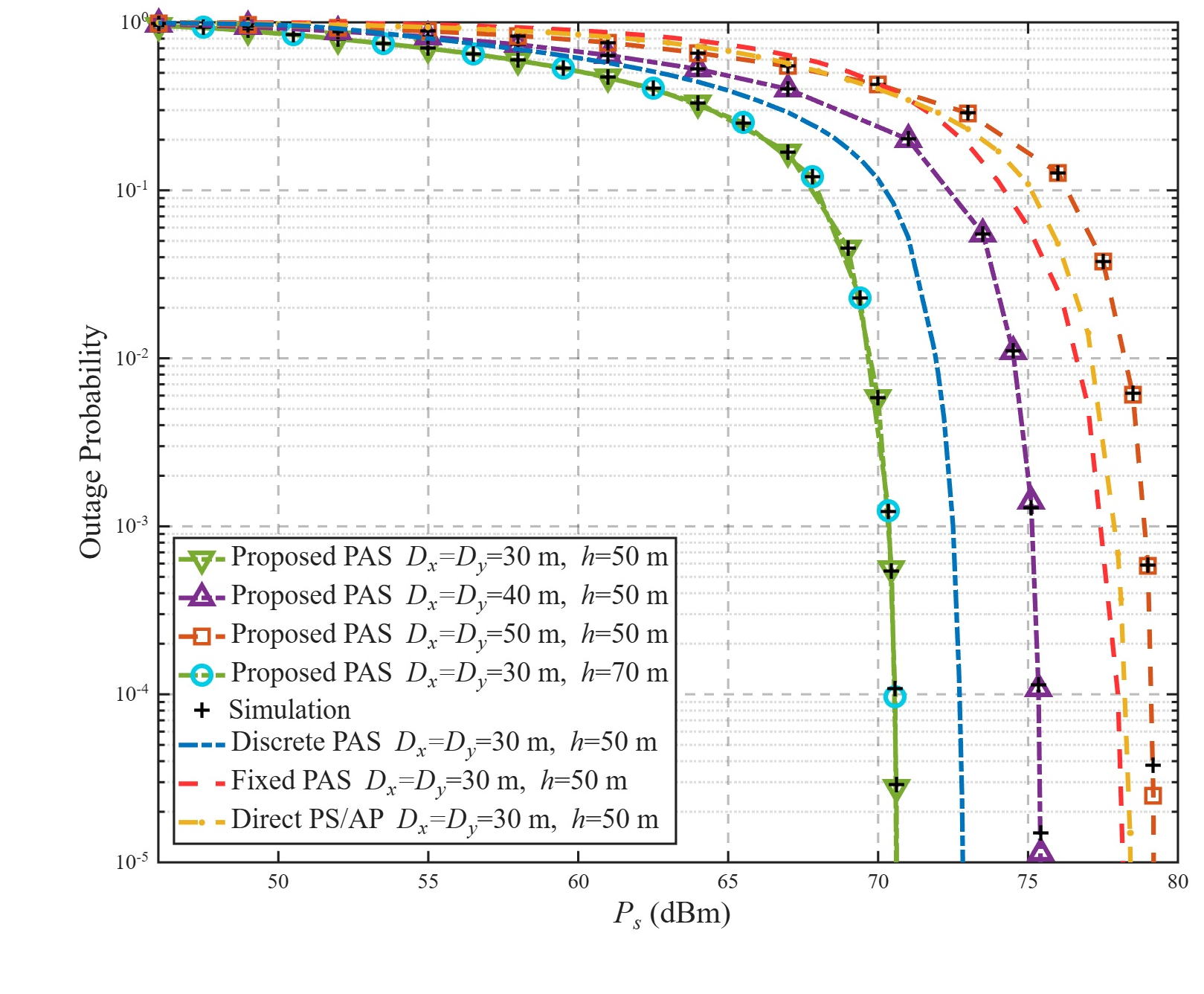}
        \caption{Front-side scenario.}
        \label{fig_Out_A}
    \end{subfigure}
    \hfill
    \begin{subfigure}{0.49\textwidth}
        \centering
        \includegraphics[width=\linewidth]{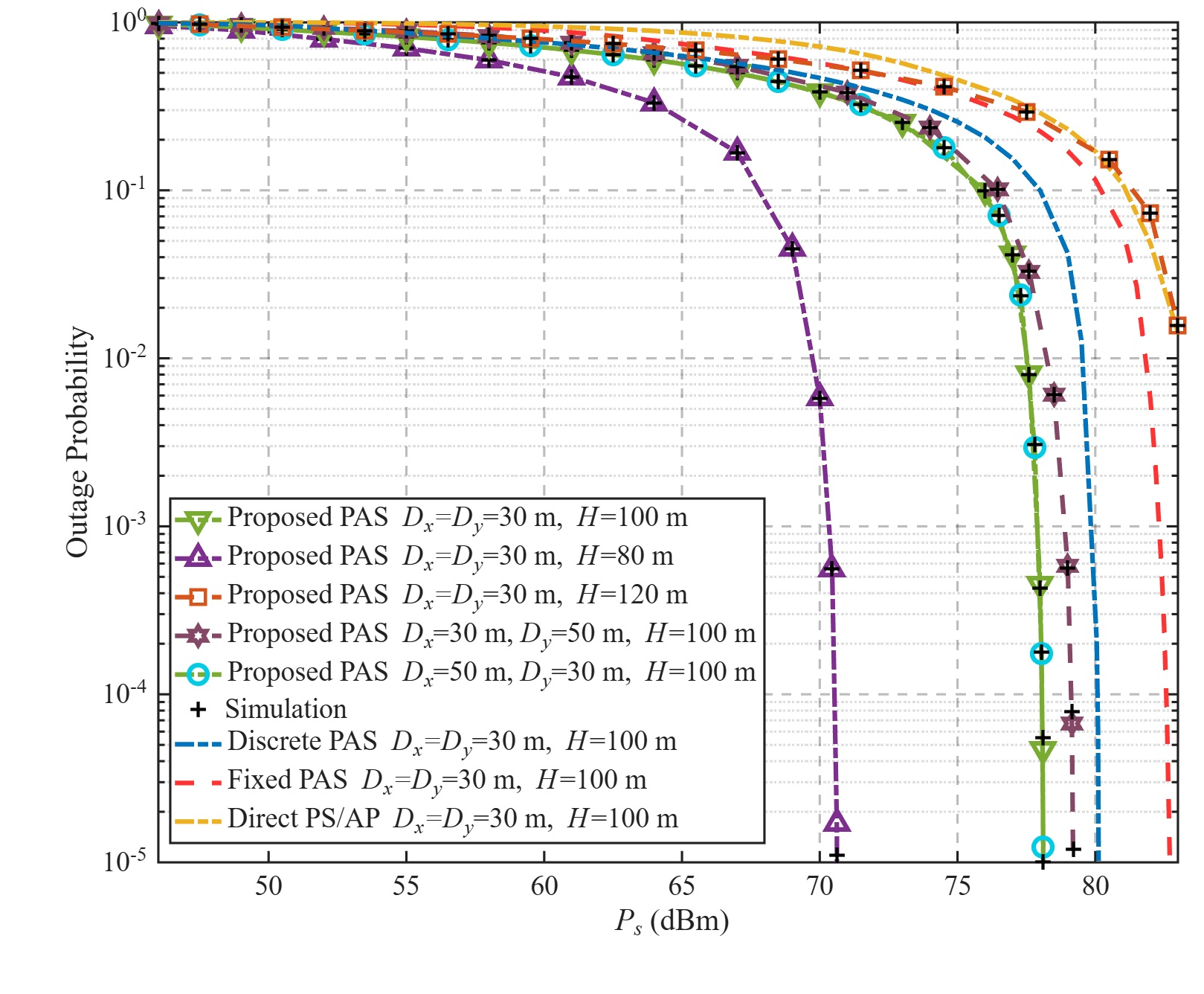}
        \caption{Rooftop scenario.}
        \label{fig_Out_B}
    \end{subfigure}
    \caption{Outage probability versus PS transmit power $P_s$ under different UAV deployment geometries.}
    \label{fig2}
\end{figure*}
\section{Simulation Results and Discussion}
This section evaluates the performance of the proposed PAS-aided UAV communication scheme and employs Monte Carlo simulations with $10^6$ realizations to validate the theoretical analysis.
Unless otherwise specified, the system parameters are set as follows: the noise power is set to $\sigma^2=-90$ dBm, the carrier frequency is $f_c=2.7$ GHz, and the effective refractive index is $n_{\mathrm{eff}}=1.4$. The default geometric parameters are $D_x=D_y=30$ m, $h=50$ m, and $H=100$ m. The frame duration is normalized as $T=1$, while the time allocation factor, energy conversion efficiency, target codeword rate, and waveguide separation distance are set to $\tau=0.4$, $\eta=0.8$, $R=2.5$ bits per channel use (BPCU), and $L=20$ m, respectively. The equivalent average waveguide transmission factors are set to $\overline{\kappa}_1=\overline{\kappa}_2=10^{-1/10}$, corresponding to a 1-dB average power loss in each waveguide. The number of GCQ nodes is $K=50$. 

For performance comparison with the proposed PAS scheme, three benchmark schemes are considered, i.e., the discrete PAS, the fixed PAS, and the direct PS/AP. 
In the discrete PAS benchmark, $N_d=5$ PAs are installed at equally spaced positions along the relevant section of each waveguide, i.e., the vertical section in the front-side scenario and the horizontal section in the rooftop scenario. For each UAV location, only the PA closest to the UAV on each waveguide is activated, while the remaining PAs are inactive.
In the fixed PAS benchmark, each waveguide is equipped with one PA at a fixed position without position adjustment. Specifically, in the front-side scenario, the PAs are placed at $(0,L/2,h/2)$ and $(0,-L/2,h/2)$, corresponding to the center position of the vertical waveguide. In the rooftop scenario, the PAs are placed at $(-D_x/2,L/2,h)$ and $(-D_x/2,-L/2,h)$, corresponding to the center position of the rooftop waveguide along the $x$-axis. 
In the direct PS/AP benchmark, the PS and AP are each equipped with a conventional antenna at $(0,L/2,h)$ and $(0,-L/2,h)$, respectively. In this scheme, the PS transfers energy directly to the UAV, which then transmits information directly to the AP. The antenna positions remain fixed in both scenarios.
These benchmarks represent discrete PA activation, fixed PA placement, and conventional direct transmission, respectively.
All schemes are evaluated under the same PS transmit power, time allocation, target codeword rate, energy conversion efficiency, noise power, and UAV deployment conditions.
\begin{figure}[t]
    \centering
    \includegraphics[width=\columnwidth]{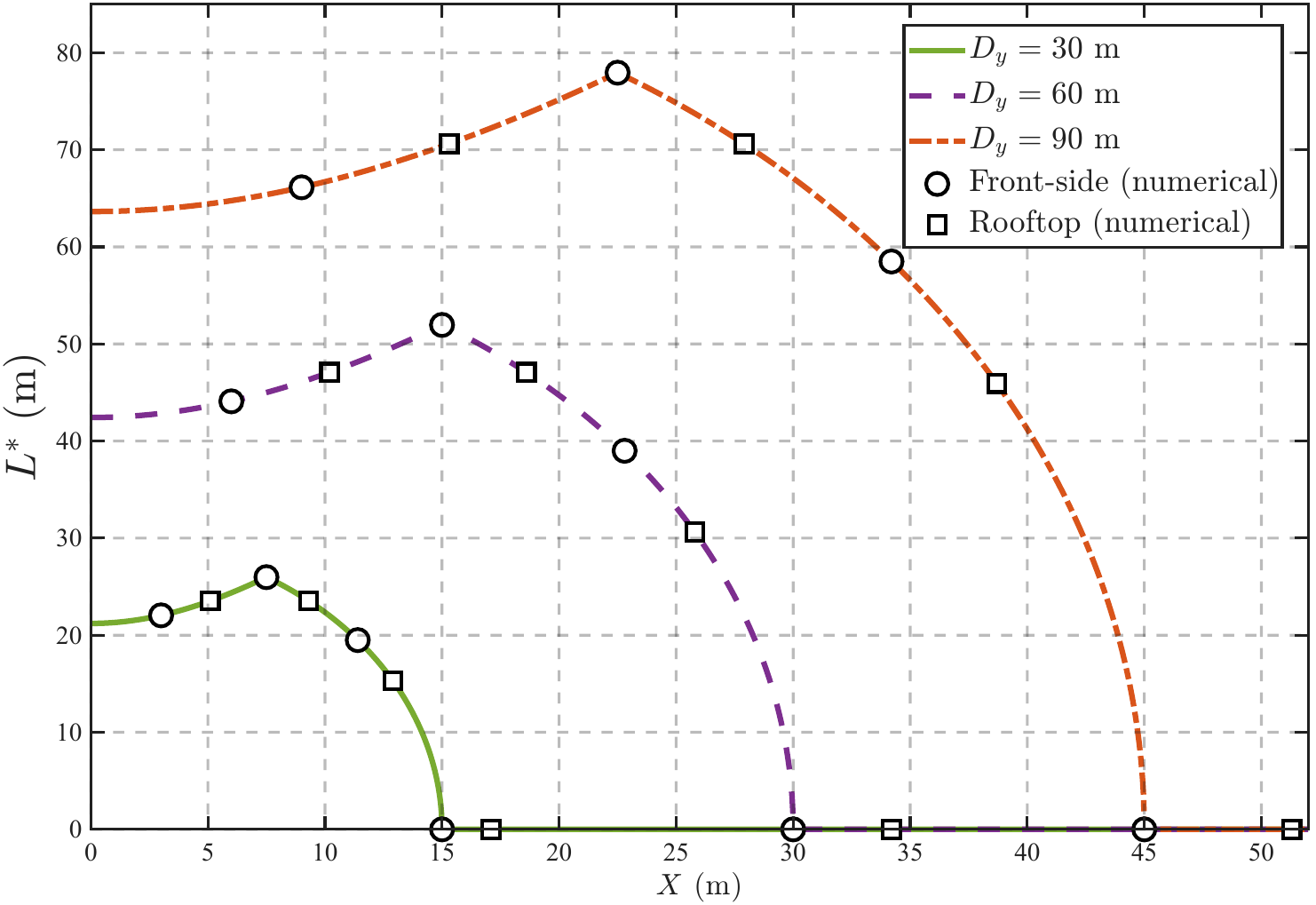}
    \caption{Optimal waveguide separation $L^*$ versus $X$ for different values of $D_y$.}
    \label{fig3}
\end{figure}

Fig.~\ref{fig2} shows the outage probability versus the PS transmit power $P_s$ under different UAV deployment conditions, where Figs.~\ref{fig2}(a) and (b) correspond to the front-side and rooftop scenarios, respectively. The results show that:
1) The theoretical results agree with the Monte Carlo simulation results in both scenarios, supporting the outage probability expressions derived in Propositions~\ref{proposition1} and~\ref{proposition2}. As $P_s$ increases, the outage probability decreases for all considered schemes.
2) In the front-side scenario, increasing $D_x=D_y$ from $30$ m to $50$ m leads to a higher outage probability due to the larger UAV deployment region. However, the outage probability curves for $h=50$ m and $h=70$ m overlap when $D_x=D_y=30$ m. This is because the PAs are adjusted to the UAV altitude, removing the dependence of the free-space propagation distances on $z_m$.
3) In the rooftop scenario, increasing $H$ from $80$ m to $120$ m with $h=50$ m increases the outage probability due to the larger vertical deployment range $H-h$. Similarly, increasing $D_y$ from $30$ m to $50$ m degrades the outage performance. In contrast, the outage probability remains unchanged when $D_x$ increases from $30$ m to $50$ m under the same $D_y$, $H$, and $h$, since the horizontal PA adjustment removes the dependence on $x_m$. These results are consistent with Remark~\ref{remark1} under the considered waveguide loss model.
4) Under the same reference deployment conditions, the proposed PAS achieves a lower outage probability than the discrete PAS, fixed PAS, and direct PS/AP schemes in both scenarios. This improvement comes from adjusting the PA positions according to the UAV location, thereby reducing the free-space propagation distances in both the ET and IT links.

\begin{figure}[!t] 
\centering
\begin{subfigure}{\columnwidth}
\centering
\includegraphics[width=0.85\linewidth]{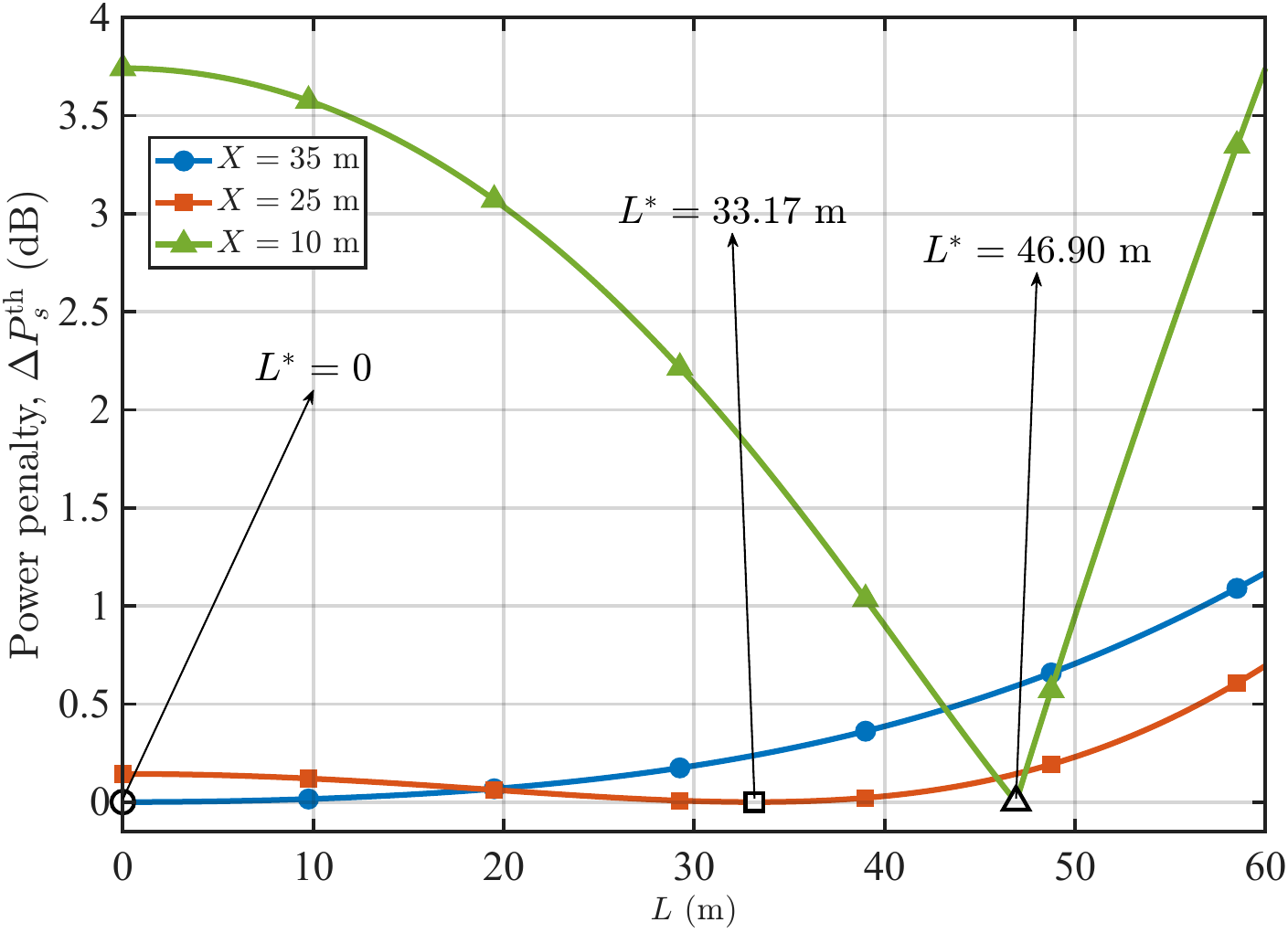}
\caption{Power penalty versus $L$ with $D_y=60$ m.}
\end{subfigure}
\begin{subfigure}{\columnwidth}
\centering
\includegraphics[width=0.85\linewidth]{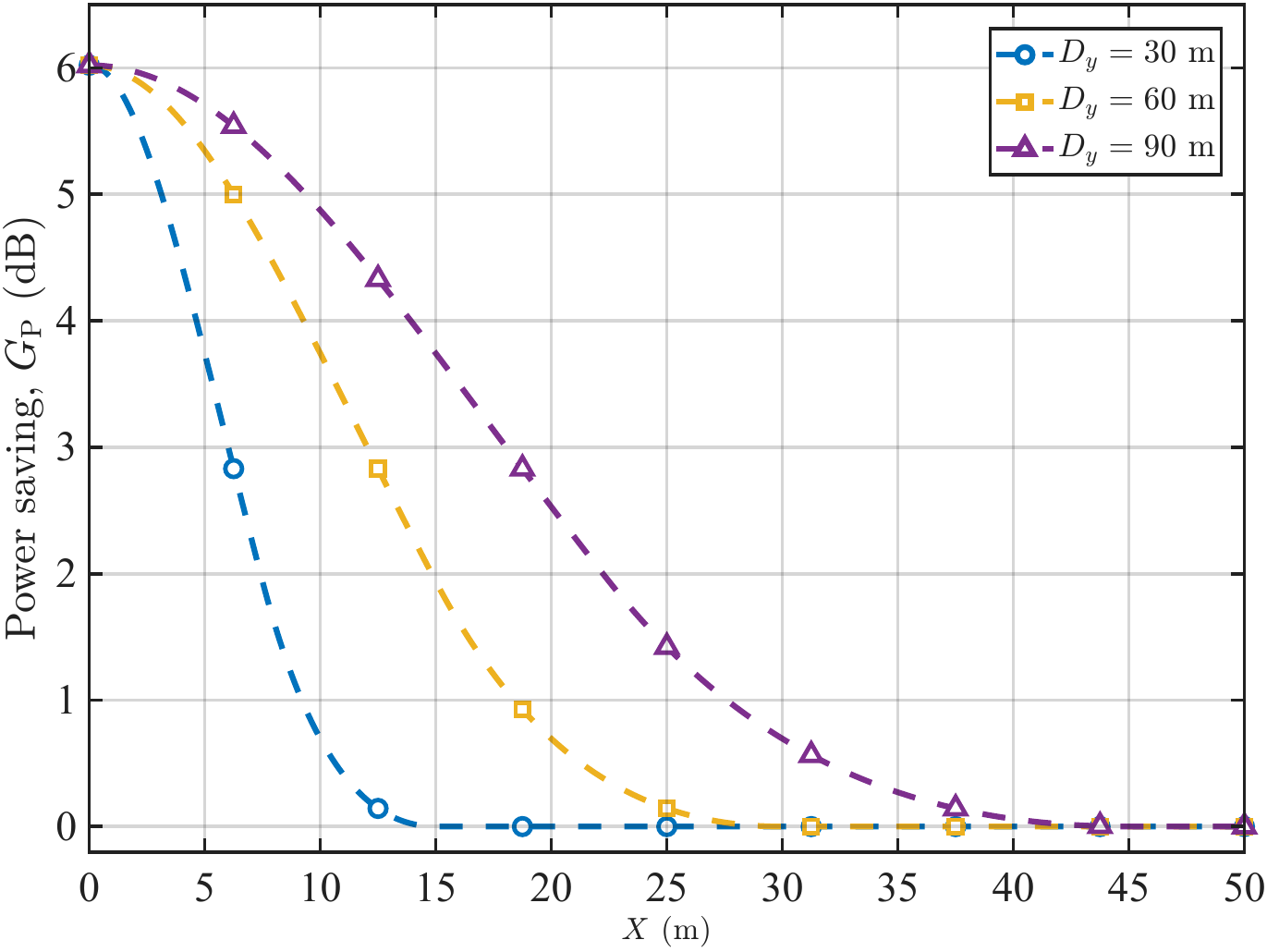}
\caption{Power saving versus $X$ for different values of $D_y$.}
\label{fig4b}
\end{subfigure}
\caption{Zero-outage transmit-power analysis under different UAV deployment geometries.}
\label{fig4}
\end{figure}
Fig.~\ref{fig3} illustrates the optimal waveguide separation distance $L^*$ versus the orthogonal deployment range $X$ for different values of $D_y$. The numerical results are obtained by minimizing the maximum squared-distance product over the UAV service region. The results show that:
1) The optimal waveguide separations obtained through numerical optimization agree with the analytical results in Proposition~\ref{proposition3} and Corollary~\ref{corollary1} for both scenarios, supporting the derived expressions.
2) For a given $D_y$, the optimal separation $L^*$ first increases and then decreases as $X$ increases. Specifically, $L^*$ reaches its maximum at $X=D_y/4$ and decreases to zero when $X=D_y/2$. This confirms the three deployment regimes characterized in Proposition~\ref{proposition3}, where the preferred waveguide configuration changes with the UAV service-region geometry.
3) A larger $D_y$ generally requires a greater waveguide separation for a given $X$. In particular, the optimal separation becomes zero at $X=15$ m, $30$ m, and $45$ m for $D_y=30$ m, $60$ m, and $90$ m, respectively. This indicates that the transition from separated to co-located waveguides depends on the relative dimensions of the UAV service region.

To evaluate the transmit-power benefit of waveguide separation optimization, we define the power penalty relative to the optimal separation and the power saving relative to the co-located waveguide configuration as
$\Delta P_s^{\mathrm th}(L)=10\log_{10}\left(\frac{P_s^{\mathrm th}(L)}{P_s^{\mathrm th}(L^*)}\right)$, $G_{\mathrm P}=10\log_{10}\left(\frac{P_s^{\mathrm th}(0)}{P_s^{\mathrm th}(L^*)}\right)$, respectively.
Fig.~\ref{fig4} shows the power penalty and power saving under different UAV deployment geometries. Fig.~\ref{fig4}(a) plots the power penalty versus the waveguide separation $L$, while Fig.~\ref{fig4}(b) shows the power saving versus the orthogonal deployment range $X$. The results show that:
1) In Fig.~\ref{fig4}(a), the minimum power penalty occurs at $L=L^*$, consistent with Corollary~\ref{corollary2}. For $D_y=60$ m, the optimal separations are $0$, $33.17$ m, and $46.90$ m for $X=35$ m, $25$ m, and $10$ m, respectively. These results show that the waveguide separation minimizing the maximum squared-distance product also minimizes the transmit power required to achieve zero outage.
2) The power penalty depends on the deployment geometry and the selected waveguide separation. For $X=10$ m, the co-located configuration with $L=0$ requires about $3.7$ dB more transmit power than the optimal configuration. In contrast, the corresponding penalty is only about $0.14$ dB for $X=25$ m. This shows that the power reduction achieved by optimizing $L$ depends on the UAV service-region geometry.
3) Fig.~\ref{fig4}(b) shows that the power saving decreases as $X$ increases. For a fixed positive $X$, a larger $D_y$ can provide a greater power saving. When $X\geq D_y/2$, the optimal separation becomes $L^*=0$, and the power saving vanishes. These results indicate that the benefit of waveguide separation optimization depends on the relative dimensions of the UAV service region.
\begin{figure}[t]
   \centering
   \includegraphics[width=0.4\textwidth,height=0.3\textwidth]{"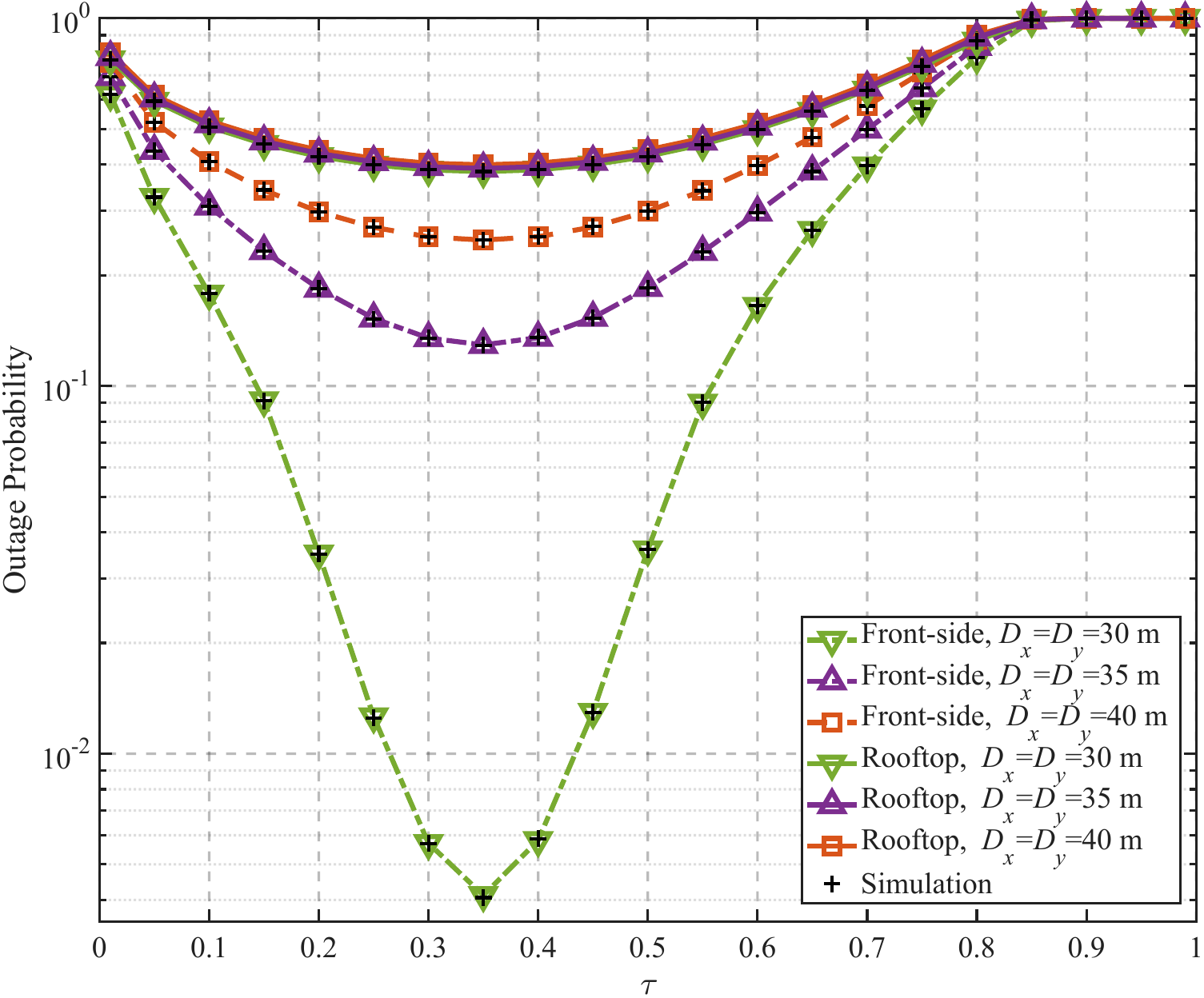"}
    \captionsetup{font={footnotesize}} 
    \caption{Outage probability versus the time allocation factor $\tau$ under different building dimensions and deployment scenarios, where $P_s=70$ dBm.}
    \label{fig5}
\end{figure}
\begin{figure}[t]
   \centering
   \includegraphics[width=0.4\textwidth,height=0.3\textwidth]{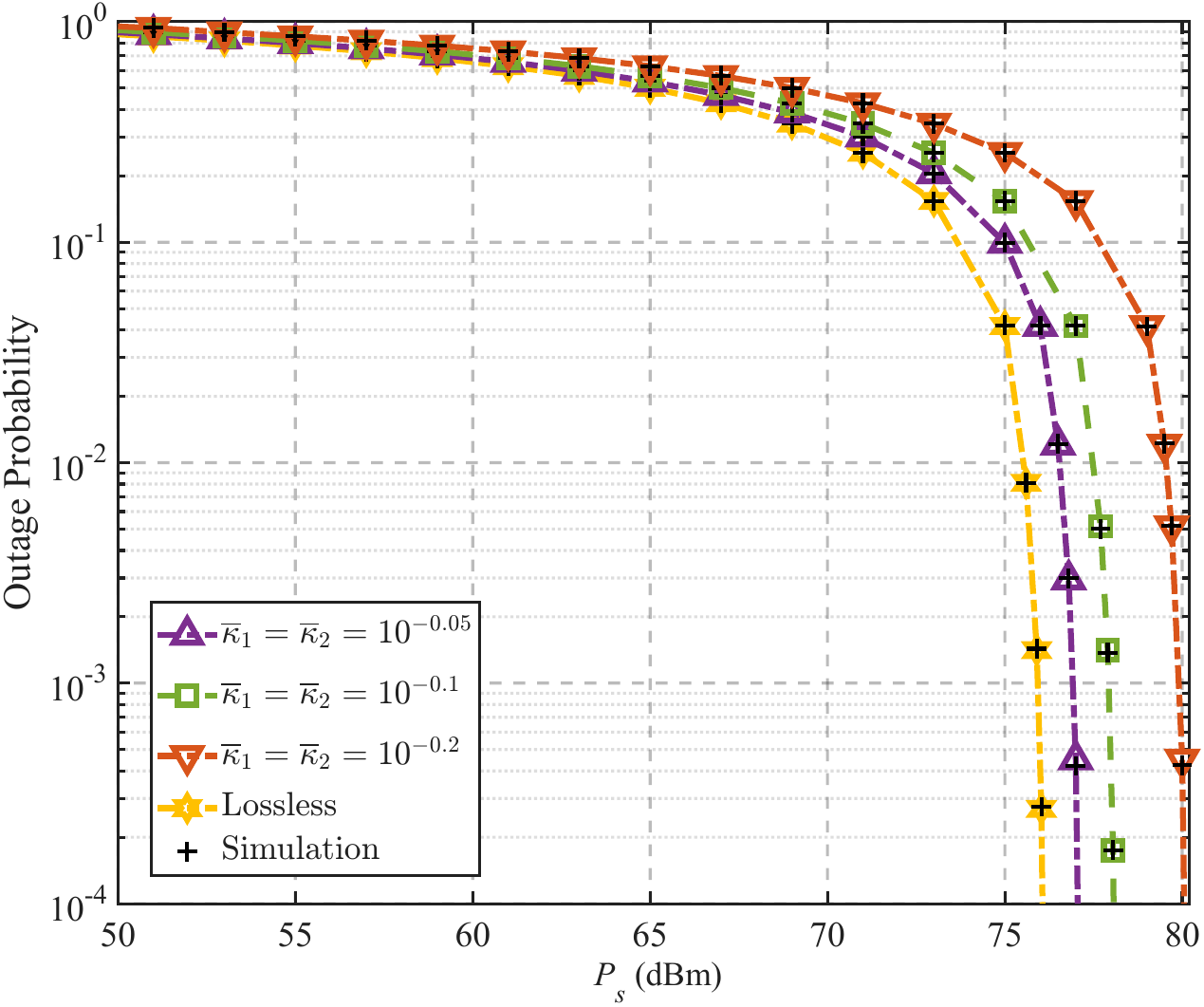}
    \captionsetup{font={footnotesize}} 
    \caption{Outage probability versus transmit power $P_s$ for different normalized waveguide transmission factors.}
    \label{fig6}
\end{figure}

Fig.~\ref{fig5} depicts the outage probability versus the time allocation factor $\tau$ for different UAV deployment geometries in both scenarios and illustrates the trade-off between the ET duration and the IT duration. The results show that:
1) The outage probability first decreases and then increases with $\tau$ in both scenarios. When $\tau$ is small, the UAV harvests less energy during the ET phase. In contrast, a large $\tau$ leaves less time for IT and increases the SNR required to meet the target codeword rate. These two effects lead to an optimal time allocation.
2) For the considered target codeword rate of $R=2.5$ BPCU, the minimum outage probability occurs near $\tau=0.35$ for all deployment geometries. This agrees with $\tau^*\approx0.3493$, obtained by maximizing the $\tau$-dependent term $\tau/[(1-\tau)(2^{R/(1-\tau)}-1)]$ in the threshold $\chi$ defined in Proposition~\ref{proposition1}. This indicates that the optimal time allocation depends on the target codeword rate under the adopted model.
3) The deployment-region geometry affects the outage probability through the propagation distances between the UAV and the PAs, but does not change the time allocation factor that maximizes $\chi$. Therefore, the outage probability curves differ across the considered geometries while sharing a common optimal time allocation.

Fig.~\ref{fig6} illustrates the outage probability versus the transmit power $P_s$ for different equivalent transmission factors $\overline{\kappa}_1$ and $\overline{\kappa}_2$. The results show that:
1) The outage probability decreases as $P_s$ increases for all transmission factors, while a lower transmission factor leads to a higher outage probability at the same transmit power. This is because the waveguide transmission loss reduces the effective received power in both the ET and IT phases.
2) Compared with the lossless case, the curves with smaller $\overline{\kappa}_1$ and $\overline{\kappa}_2$ shift toward higher transmit-power values. This indicates that additional transmit power is required to compensate for the power loss introduced by the dielectric waveguides. Therefore, the waveguide transmission factors mainly affect the transmit-power requirement of the system.
3) This shift is consistent with the multiplicative role of $\overline{\kappa}_1\overline{\kappa}_2$ in the received SNR and the zero-outage power threshold. Under the adopted model, the optimal waveguide separation remains determined by the deployment geometry.
\begin{figure}[t]
    \centering
    \includegraphics[width=\columnwidth]{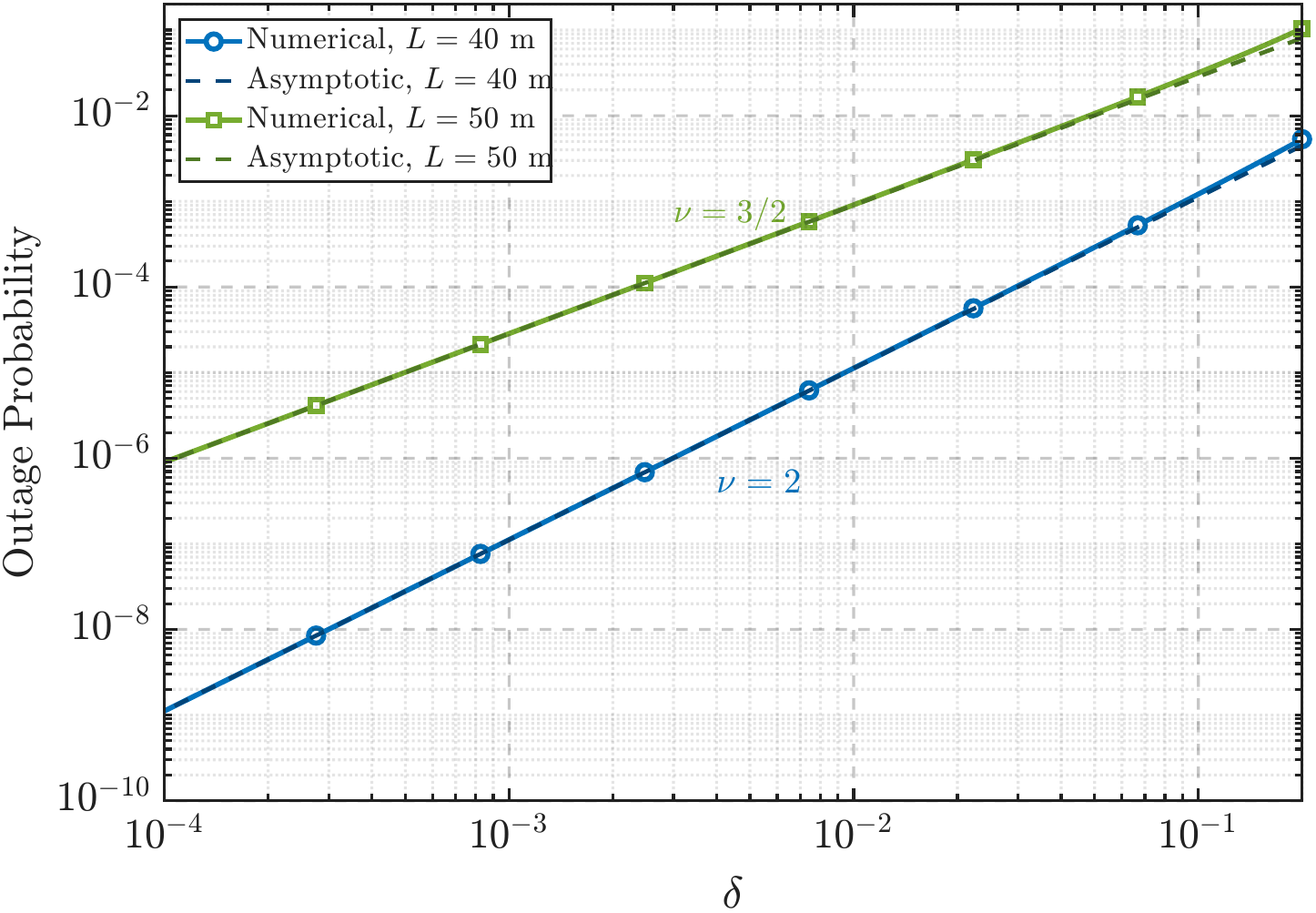}
    \caption{Near-threshold outage probability for different waveguide separations, where $X=10$ m and $D_y=60$ m.}
    \label{fig7}
\end{figure}

Fig.~\ref{fig7} shows the near-threshold outage probability versus the normalized power gap $\delta$ for different waveguide separations, with $X=10$ m and $D_y=60$ m. The numerical results are obtained by direct integration, while the asymptotic results follow from Proposition~\ref{proposition5}. The results show that:
1) The numerical outage probability closely follows the asymptotic expressions as $\delta$ decreases. For $L=40$ m and $L=50$ m, the fitted log-log slopes are $2.0001$ and $1.5001$, respectively, agreeing with the theoretical exponents of $2$ and $3/2$.
2) At $\delta=10^{-4}$, the ratios of the numerical outage probability to the asymptotic outage probability are $1.00008$ and $1.00009$ for $L=40$ m and $L=50$ m, respectively. Both ratios are close to one, supporting the accuracy of the asymptotic expressions near the zero-outage threshold.
3) At the critical separation $L_c=\sqrt{4X^2+D_y^2/2}\approx46.90$ m, the fitted slope is $1.5008$, and the numerical-to-asymptotic outage probability ratio is $1.00122$ at $\delta=10^{-4}$. These results are consistent with the $3/2$ scaling law predicted by Proposition~\ref{proposition5} at the critical separation.
\section{Conclusion}
This work investigated PAS-aided UAV communications with joint vertical-horizontal dielectric waveguides in the front-side and rooftop scenarios. The outage performance was analyzed in both scenarios under a 3D random UAV location model, and closed-form expressions for the outage probability were derived. Under the adopted equivalent waveguide transmission model, location-adaptive PA placement makes the received SNR independent of UAV altitude in the front-side scenario and of the horizontal UAV coordinate along the waveguides in the rooftop scenario. For the fixed waveguide deployment, a closed-form expression for optimal waveguide separation was obtained by minimizing the maximum squared-distance product over the UAV service region. The optimal waveguide separation also minimizes the PS transmit power required to achieve zero outage. Near this threshold, the outage probability follows two geometric scaling laws with exponents of $2$ and $3/2$, depending on the worst-case UAV locations. Numerical results support the theoretical analysis and demonstrate improved communication reliability over the discrete PAS, fixed PAS, and direct PS/AP benchmarks under the considered settings. Although waveguide transmission loss increases the required transmit power, it does not change the optimal waveguide separation under the adopted model. 
\begin{appendices}
\section{Proof of Proposition 1}
\label{Proof of Proposition 1}
For the front-side scenario, the path-loss-minimizing PA positions give $z_1^{\mathrm{pin}}=z_2^{\mathrm{pin}}=z_m$. Substituting these positions into~\eqref{SNR_a} and using the outage condition in~\eqref{P_out}, the outage event can be rewritten as
\begin{equation}
\label{eq:outage_front_revised}
 x_m^2>\theta(y_m),
\end{equation}
where $\theta(y)=\sqrt{\chi+L^2y^2}-y^2-L^2/4$. Let $\mathcal E_A=\{x_m^2>\theta(y_m)\}$ denote the outage event in the front-side scenario. Since $x_m\sim\mathcal U[0,D_x]$, the conditional outage probability is given by
\begin{equation}
\label{eq:qA}
\Pr[\mathcal E_A\mid y_m]=
\begin{cases}
1, & \theta(y_m)\le0,\\[1mm]
1-\dfrac{\sqrt{\theta(y_m)}}{D_x}, &0<\theta(y_m)<D_x^2,\\[2mm]
0, &\theta(y_m)\ge D_x^2.
\end{cases}
\end{equation}
Using symmetry about $y_m=0$, the outage probability is given by
\begin{equation}
\label{eq:PoutA_exact}
P_{\mathrm out}^{A}=\frac{2}{D_y}\int_{0}^{D_y/2}
\Pr[\mathcal E_A\mid y]\,\mathrm dy.
\end{equation}

The full-outage boundaries follow from $\theta(y)=0$, or $(y^2-L^2/4)^2=\chi$. Using $a$ and $b$ defined in Proposition~\ref{proposition1}, we have $\theta(y)\le0$ for $0\le y<a$ and $y\ge b$. The zero-outage boundaries satisfy $\theta(y)=D_x^2$, which can be written as
\begin{equation}
\label{eq:root_A}
\left(y^2-\frac{L^2}{4}+D_x^2\right)^2=\chi-D_x^2L^2.
\end{equation}
Under $\mathcal C_{A,1}$, the two endpoints of a positive-length zero-outage interval are $c_0$ and $c_1$. Hence, $\theta(y)\ge D_x^2$ for $c_0\le y\le c_1$, while the partial-outage intervals are $(a,c_0)$ and $(c_1,b)$. Under $\mathcal C_{A,0}$, there is no positive-length zero-outage interval, and the partial-outage interval is $(a,b)$. At $\chi=D_x^2L^2$, a possible isolated zero-outage point has no effect on the outage probability integral.

For a partial-outage interval $[u,v]$, the $K$-point GCQ approximation \cite[Eq.~(25.4.38)]{1972Handbook} is given by
\begin{equation}
\label{GCQ_unified}
\begin{aligned}
&\int_u^v\left(1-\frac{\sqrt{\theta(y)}}{D_x}\right)\,\mathrm{d}y\\
&\quad\approx\frac{\pi(v-u)}{2K}
\sum_{k=1}^{K}\sqrt{1-\varpi_k^2}
\left(1-\frac{\sqrt{\theta(\zeta_k)}}{D_x}\right),
\end{aligned}
\end{equation}
where $\varpi_k=\cos((2k-1)\pi/(2K))$ and $\zeta_k=(v-u)\varpi_k/2+(v+u)/2$. The five interval pairs $(u,v)$ are $(a,D_y/2)$, $(a,b)$, $(c_1,b)$, $(c_1,D_y/2)$, and $(a,c_0)$, giving the mapped nodes $\varphi_{k,1},\ldots,\varphi_{k,5}$ in Proposition~\ref{proposition1}. The intervals involving $c_0$ or $c_1$ are used only under $\mathcal C_{A,1}$.

The full-outage intervals contribute their lengths, while the zero-outage intervals contribute zero. Intersecting these intervals with $[0,D_y/2]$, we obtain the eight cases in Table~\ref{tab1}. In the last case, $c_0=0$ and $D_y/2\le c_1$, so the entire service region is in the zero-outage interval.

\section{Proof of Proposition 2}
\label{Proof of Proposition 2}
The outage event in the rooftop scenario is denoted by $\mathcal E_B=\{(z_m-h)^2>\theta(y_m)\}$. Since $z_m-h\sim\mathcal U[0,H-h]$, the conditional outage probability is given by
\begin{equation}
\label{eq:qB}
\Pr[\mathcal E_B\mid y_m]=
\begin{cases}
1, & \theta(y_m)\le0,\\[1mm]
1-\dfrac{\sqrt{\theta(y_m)}}{H-h}, &0<\theta(y_m)<(H-h)^2,\\[2mm]
0, &\theta(y_m)\ge(H-h)^2.
\end{cases}
\end{equation}
By symmetry, the outage probability is given by
\begin{equation}
\label{eq:PoutB_exact}
P_{\mathrm out}^{B}=\frac{2}{D_y}\int_0^{D_y/2}
\Pr[\mathcal E_B\mid y]\,\mathrm dy.
\end{equation}
The full-outage boundaries are the same $a$ and $b$ as in Appendix~\ref{Proof of Proposition 1}. The zero-outage boundaries are now given by
\begin{equation}
\label{eq:root_B}
\left(y^2-\frac{L^2}{4}+(H-h)^2\right)^2=\chi-(H-h)^2L^2.
\end{equation}
Under $\mathcal C_{B,1}$, $d_0$ and $d$ are the endpoints of the positive-length zero-outage interval. The partial-outage intervals are $(a,d_0)$ and $(d,b)$. Under $\mathcal C_{B,0}$, the only partial-outage interval is $(a,b)$. Applying~\eqref{GCQ_unified} with $D_x$ replaced by $H-h$ and using $\phi_{k,1},\ldots,\phi_{k,5}$, we obtain the eight cases in Table~\ref{tab2}. The last row is the zero-outage case $d_0=0$ and $D_y/2\le d$.
\section{Proof of Proposition 5}
\label{Proof of Proposition 5}
After applying the path-loss-minimizing PA adjustment, the outage probability depends only on $r\in[0,X]$ and $y_m\in[-D_y/2,D_y/2]$. Since $r$ and $y_m$ are uniformly distributed, their joint probability density function (PDF) is given by $f_{r,y_m}(r,y_m)=1/(XD_y)$. Let $\Delta\triangleq D_{\max}(L)-\chi=D_{\max}(L)\delta$.

First, consider $L^2<4X^2+D_y^2/2$. In this case, the two worst-case locations are $(X,\pm D_y/2)$. For either point, let $\xi=X-r$ and $\nu=D_y/2-|y_m|$. As $\xi\rightarrow0$ and $\nu\rightarrow0$, the first-order expansion is
\begin{equation}
D_{\mathrm b}(L)-D(r,y_m)=A_{\mathrm{b}}\xi+B_{\mathrm{b}}\nu+o(\xi+\nu),
\end{equation}
where
$A_{\mathrm{b}}=4X\left(X^2+\frac{D_y^2}{4}+\frac{L^2}{4}\right)$ and $B_{\mathrm{b}}=2D_y\left(X^2+\frac{D_y^2}{4}-\frac{L^2}{4}\right)$.

Thus, the local outage region is described by $A_{\mathrm{b}}\xi+B_{\mathrm{b}}\nu<\Delta$. Its area around each worst-case point is $\Delta^2/(2A_{\mathrm b}B_{\mathrm b})$. Accounting for the two symmetric points and normalizing by the total area $XD_y$, we have
\begin{equation}
P_{\mathrm out}=G_{\mathrm b}(L)\delta^2+o(\delta^2),
\end{equation}
where $G_{\mathrm b}(L)$ is given in Proposition~\ref{proposition5}.

Next, consider $L^2\geq4X^2+D_y^2/2$, for which $(X,0)$ is a worst-case location. Let $\xi=X-r$. As $\xi\rightarrow0$ and $y_m\rightarrow0$, the local expansion is given by
\begin{equation}
D_{\mathrm c}(L)-D(r,y_m)=A_{\mathrm{c}}\xi+C_{\mathrm c}y_m^2+o(\xi+y_m^2),
\end{equation}
where
\begin{equation}
A_{\mathrm{c}}=4X\left(X^2+\frac{L^2}{4}\right),
\qquad
C_{\mathrm{c}}=\frac{L^2}{2}-2X^2.
\end{equation}
The corresponding outage region is described by $A_{\mathrm{c}}\xi+C_{\mathrm c}y_m^2<\Delta$, whose leading-order area is $4\Delta^{3/2}/(3A_{\mathrm c}\sqrt{C_{\mathrm{c}}})$. Normalizing by $XD_y$, we have
\begin{equation}
P_{\mathrm out}=G_{\mathrm c}(L)\delta^{3/2}+o(\delta^{3/2}),
\end{equation}
where $G_{\mathrm c}(L)$ is given in Proposition~\ref{proposition5}.

At $L^2=4X^2+D_y^2/2$, the lateral-boundary points also attain $D_{\max}(L)$. Their contribution is of order $\delta^2$. Since $\delta^2=o(\delta^{3/2})$ as $\delta\rightarrow0$, the contribution from $(X,0)$ dominates, and the $\delta^{3/2}$ scaling remains unchanged.
This completes the proof.
\end{appendices}
\bibliographystyle{IEEEtran}
\bibliography{citaion.bib}

\end{document}